\documentclass[11pt]{article}

\usepackage[a4paper,margin=2.1cm]{geometry}
\usepackage[utf8]{inputenc}
\usepackage[T1]{fontenc}
\usepackage{lmodern}
\usepackage{microtype}
\usepackage{setspace}
\usepackage[switch,pagewise]{lineno}   % line numbers for drafts; remove \linenumbers to drop
\usepackage{float}

\usepackage{authblk}

\usepackage[labelfont={bf,color=black!70}]{caption}
\usepackage{sidenotes,graphicx}
\DeclareCaptionStyle{marginfigure}{labelfont={bf,color=black!70},font={color=black!70,footnotesize,bf}}   
\usepackage{etoolbox}
\makeatletter
\g@addto@macro\@floatboxreset{\centering}
\makeatother
\usepackage{amsmath,amssymb,bm}
\graphicspath{{../../ephysbudget/papers/decbudget/figures/}}
\usepackage{booktabs}
\usepackage{siunitx}
\usepackage{xcolor}
\usepackage[round,authoryear]{natbib}
\usepackage[colorlinks=true,linkcolor=blue!50!black,citecolor=blue!50!black,
            urlcolor=blue!50!black]{hyperref}
\usepackage[capitalise,noabbrev]{cleveref}

\newcommand{\dprime}{d'}
\newcommand{\dsq}{d'^{2}}

\newcommand{\codeD}{\mathbf{\Delta}}
\newcommand{\Ineur}{\mathcal{I}}   % neural information (FRAMEWORK: ℑ, stage `neur`)
\newcommand{\Ceil}{\mathrm{Ceil}}
\newcommand{\fac}[1]{\alpha_{\mathrm{#1}}}
\newcommand{\adip}{\fac{dip}}
\newcommand{\abg}{\fac{bg}}
\newcommand{\aproj}{\fac{proj}}
\newcommand{\achan}{\fac{chan}}
\newcommand{\anoise}{\fac{noise}}
\newcommand{\abody}{\fac{body}}
\newcommand{\aclean}{\fac{clean}}
\newcommand{\agen}{\fac{gen}}
\newcommand{\etaclass}{\eta_{\mathrm{class}}}
\newcommand{\etadata}{\eta_{\mathrm{data}}}

\newcommand{\hyp}[1]{\textbf{\textsf{#1}}}

\newcommand{\vect}[1]{\bm{#1}}

\usepackage{csquotes} % to get curly quotes
\MakeOuterQuote{"}

\title{\textbf{An information budget for neural decoding}}
\author[1,2]{Michael X Cohen, PhD}
\affil[1]{Sincxpress Education, SRL}
\affil[2]{Araya Inc.}
\begin{document}
\maketitle
% \linenumbers

\begin{abstract}
Decoding accuracy is used as evidence for neural representations, as the objective of brain-computer interfaces, and as the premise of neural-data regulation, yet it confounds how much information a recording contains with how well a decoder extracts it. We present a decoding information budget that follows an explicit neural code from spikes to electrodes, and computes the information available to an ideal observer at each stage. The budget separates the losses due to the physics of the measurement, instrument noise, code-unrelated brain and body activity, decoders and training data, and differences between people, and converts information into the recording time needed for a given accuracy. Simulations combine biophysical transfer kernels with a realistic head model for EEG and near-field models for ECoG and intracortical recordings. The framework provides a ceiling against which empirical decoding results can be interpreted, and it is implemented as a Python package in which every assumption is an explicit parameter.
\end{abstract}

% > ------ INTRODUCTION ------ < %
\section{Introduction}
Multivariate decoding has become a standard way to quantify the information available in brain signals. In cognitive neuroscience, successful classification is taken as evidence that a representation is present \citep{haxby2001,kingdehaene2014,grootswagers2017}. In brain-computer interfaces (BCIs), decoding accuracy is the objective itself \citep{wolpaw2002,lotte2018}, with applications ranging from restoring motor function in patients with disabilities to improving mental health disorders like depression to interactive video games. And decoding is increasingly the subject of law and regulation: several jurisdictions now treat neural data as a protected category, largely on the premise that such data could reveal mental states or other personal information \citep{ienca2017,yuste2017,chile2021,colorado2024,california2024}.

All three uses depend on a quantity that is poorly understood and difficult to quantify: The gap between the information in a recording, and the performance of a practical machine-learning decoder. Part of that gap is due to the location of the electrodes. For example, intracortical arrays and ECoG can decode attempted speech and movement at rates that approach natural behavior \citep{willett2023,metzger2023,card2024}, and reveal functional organization at millimeter scales \citep{bouchard2013}. Recorded at the scalp, however, the same cortical activity supports at best coarse distinctions \citep{panachakel2021}, and some of what is decoded comes from muscles and eyes rather than from the brain \citep{goncharova2003,whitham2007}.

How much of this gap reflects fundamental physical limitations vs. temporary limitations of current hardware and algorithms is unclear. That is, given a neural code that is perfectly decodable from the neurons themselves, how much of the information survives to the electrodes? What factors determine the loss of decodability, and are these physical limitations that cannot be overcome, or is the information present but transformed in a way that would enable better hardware and software to achieve higher decoding performance?

Answering this question is important for multiple reasons, including:
\begin{itemize}
  \item \textit{Neuroscience research}. A ceiling is needed to interpret decoder performance. A failure to decode a variable from EEG is commonly reported as a null result, but without a ceiling there is no way to distinguish between a ``neural null result'' (the information is not dissociated by neurons), a ``biophysical null result'' (the information is mixed and irretrievably degraded by the time it reaches the electrodes), and an ``algorithmic null result'' (the information is present at the electrodes but the decoder cannot isolate that information) \citep{hebart2018}.
  \item \textit{BCI development}. Understanding the factors that explain the discrepancy between performance of invasive and non-invasive recordings will guide engineering investments: more electrodes, lower-noise amplifiers, a different modality, more training data, or better algorithms.
  \item \textit{Policy and regulations}. Consumer EEG devices are proliferating, recordings are stored by device makers \citep{genser2024}, and decoders improve every year \citep{defossez2023,jiang2024labram}. If the physical ceiling is above current decoding performance, then future algorithms could extract more from stored data ("harvest now, decode later"). On the other hand, if current performance is close to the theoretical ceiling, some concerns about "mind reading" from consumer EEG are overstated, and governance decisions should remain focused on what is currently decodable, such as identity and non-neural sources \citep{campisi2014,martinovic2012,magee2024}.
\end{itemize}

\paragraph{Factors that determine information loss.} We consider five non-exclusive factors that reduce the performance of a neural decoder.
\begin{itemize}
  \item \hyp{H1: Physics}. The information is irretrievably destroyed between neurons and electrodes, through pooling of many neurons into transmembrane currents, cancellation of opposing currents within and across cortical columns \citep{ahlfors2010}, spatial low-pass filtering by skull and scalp, and finite electrode coverage \citep{nunez2006}. This factor can be ameliorated with more or better-placed electrodes, or by using invasive recordings instead of EEG.
  \item \hyp{H2: Measurement noise}. Decoding is limited by sensor and amplifier noise, which better hardware would reduce.
  \item \hyp{H3: Code-unrelated activity}. Decoding is capped by ongoing activity unrelated to the code, which could be (1) "neural noise" (e.g., the 1/f characteristic of power spectra), (2) "cognitive noise" (e.g., the participant is distracted and not focusing on the task), or (3) signals from the body (e.g., muscle activity, blinks, eye movements) that can be orders of magnitude larger than neural signals, although body information can boost decoding for some states (e.g., people tend to blink more when tired). Additional sensors (e.g., for eye movements and muscle activity) and behavioral assessments can partially ameliorate this loss; data cleaning and better algorithms can help a practical decoder approach the ceiling, but cannot raise it.
  \item \hyp{H4: Algorithms}. Decoders and the amount of training data are the bottleneck, and a better algorithm applied to the same recordings would perform better. By analogy, one can compare the state of computer vision before vs. after AlexNet, or computer language generation before vs. after the Transformer architecture (that is, better algorithms led to better performance even without changing the training data).
  \item \hyp{H5: Generalization}. Information is present in each person's recordings, but decoders that aggregate across participants (e.g., foundation models) under-perform within-participant. This factor can be remedied by calibrating population models to each person by incorporating individual anatomy and electrode placements, and by fine-tuning population-level models (e.g., using LoRA layers).
\end{itemize}

Our goal here is to develop a framework that starts from an explicit neural code, propagates it through biophysically grounded neuron-to-current transfer and a realistic head model, and yields an ideal-observer bound against which practical decoders can be evaluated. The work is based on biophysical forward modelling of multicompartment neurons to current dipoles and extracranial potentials \citep{naess2021,hagen2022,neymotin2020}, and quantifying decodable information via linear Fisher information \citep{morenobote2014,kanitscheider2015}. We limit ourselves to linearly separable codes (that is, changes in firing rates in populations of neurons), but our framework is easily extendable to nonlinearly separable coding schemes (e.g., based on narrowband power or synchronization).
% > ------ INTRODUCTION ------ < %

% > ------ INFO-BUDGET FRAMEWORK ------ < %
\section{The neural decoding information budget framework} \label{sec:framework}
\paragraph{The decoding information budget} This is the successive decrement in decodability as the measurement gets further from the source, and as various sources of noise, signal loss, and mixing reduce the signal-to-noise ratio. We formalized this framework by taking inspiration partly from telecommunications engineering, where a link budget tracks how a signal and its noise change from transmitter to receiver; partly from information theory, which bounds the information that can arrive \citep{shannon1948,friis1944,sklar2001}; and partly from medical imaging, where image quality is defined by how well an imaging system supports a specified task \citep{barrett1993,barrett2004}.

\paragraph{The code} \emph{Code} is the neural pattern to be decoded, and can correspond to a perceptual or cognitive operation, a mental or emotional state, a sleep stage, or an intended movement like a hand gripping or a word being uttered. Each state is expressed as a pattern of neural activity distributed across excitatory and/or inhibitory cells.

Decodability is not a property of a \textit{single} neural state, but instead depends on the \emph{difference} between the states to be discriminated, which we term $\codeD$. Two states that activate overlapping neurons with similar timing are hard to tell apart with any recording; two states that differ in location by a few millimeters may be trivially separable with an intracortical array yet indistinguishable at the scalp.

We assume the codes are rate codes: under each alternative, a fraction of the neurons in a patch of cortex briefly raise their firing rate. A code is then described by: the spatial extent and location of the patches, how much the codes overlap, the time course and synchrony of the rate change, the size of the rate change and the fraction of neurons that carry it, how often coding events occur, and (for EEG) how strongly the state is expressed in the body, for example in facial muscles.

\paragraph{Measuring information} Detectability ($\dsq$) quantifies how well an ideal observer can tell two states apart from one coding event, in units of the noise. $\dprime = 1$ corresponds to a classification accuracy of $69\%$, and $\dprime = 2$ corresponds to $84\%$. Detectability has two desirable properties for our framework. First, it accumulates: when the same state persists over independent coding events, $\dsq$ adds, so information can be expressed per second of recording, and the amount of data needed to reach a target accuracy follows directly. When the state changes from event to event, the relevant measure is instead the accuracy on a single event. Second, losses compose: each stage of the measurement chain multiplies $\dsq$ by a factor, so the factors of different stages can be compared and multiplied.

The ideal observer knows the statistics of signal and noise exactly, knows when each coding event occurs, is calibrated on the person being recorded, and has unlimited training data. For the linear-Gaussian measurements considered here it is the best possible decoder of any kind, and its $\dsq$ is an upper bound on what any algorithm can extract from the same data \citep{barrett2004}. The Hotelling observer provides a closed-form solution to $\dsq$ under the assumption of linear measurement with Gaussian noise.

\begin{equation}\label{eq:hotelling}
  \dsq = \codeD^\top \mathbf{G}^\top \left(\mathbf{G}\bm{\Sigma}_{\mathrm{bg}}\mathbf{G}^\top + \bm{\Sigma}_{\mathrm{n}}\right)^{-1}\mathbf{G}\codeD
\end{equation}

$\mathbf{G}$ is the forward model, which maps source currents to the sensors (e.g., a leadfield matrix for EEG). $\bm{\Sigma}_{\mathrm{bg}}$ is the covariance of source activity that is unrelated to the code (ongoing background activity and the random timing of spikes), which reaches the sensors through the same forward model. $\bm{\Sigma}_{\mathrm{n}}$ is the covariance of noise that arises at the sensors, such as amplifier and electrode noise and, for EEG, signals from the body. The term in parentheses is thus the total noise covariance at the sensors. In the simulations, all of these quantities depend on frequency; \cref{eq:hotelling} is evaluated at each frequency and the results are summed (\cref{sec:methods}).

Without noise, the difference at the sensors, $\mathbf{G}\codeD$, is simply a linear transformation of the code difference. Any part of $\codeD$ that the forward model does not map to zero would then be perfectly detectable, however small, and information would be lost only where $\mathbf{G}$ maps a difference onto nothing, for example when the currents from the opposite walls of a sulcus cancel. Noise is what turns this geometry into a finite amount of information. $\dsq$ measures the projected difference relative to the noise in the same directions, so a small difference along quiet directions can be worth more than a large difference along noisy ones.

$\dsq$ is the squared Mahalanobis distance between the means of the two states at the sensors. It is the same quantity as the linear Fisher information used in population coding \citep{morenobote2014,kanitscheider2015}, and in the Gaussian case it sets the accuracy of the Bayes-optimal observer, which classifies a single observation correctly with probability $\Phi(\dprime/2)$ \citep{geisler2011}. This approach has several advantages: it has a closed-form solution, so it can be explored across many codes and recording configurations, and it is interpretable for science, BCI, and policy.

\Cref{eq:hotelling} describes what a linear decoder can extract. When the two states differ only in their mean activity and the noise is Gaussian with the same covariance under both states, the Bayes-optimal decoder is itself linear. No decoder, however sophisticated, can then exceed $\dsq$: nonlinear decoders such as deep networks can at best match it, and typically need more training data to do so. Nonlinear decoders can extract more when the states differ in other ways, for example in the power or synchrony of ongoing activity rather than in its mean, or when the noise is far from Gaussian. The codes in this paper are changes in firing rate, which produce differences in mean activity, so $\dsq$ is the relevant bound; codes carried by differences in covariance require the corresponding quadratic measure and we leave that open for future work.

\subsection{The framework}
We use $\Ineur$ to indicate the \textit{theoretical} maximum possible information in a code difference $\codeD$. The \textit{practical} maximum decodability is a scaled version of that: $\alpha\Ineur$, for $0\leq\alpha\leq1$. Different factors that diminish decodability get a separate $\alpha$, and our goal in this paper is to explore how these factors depend on the code and the recording, following the five hypotheses stated earlier.

\begin{figure}[!tbp]
  \centering
  \includegraphics[height=.8\textheight]{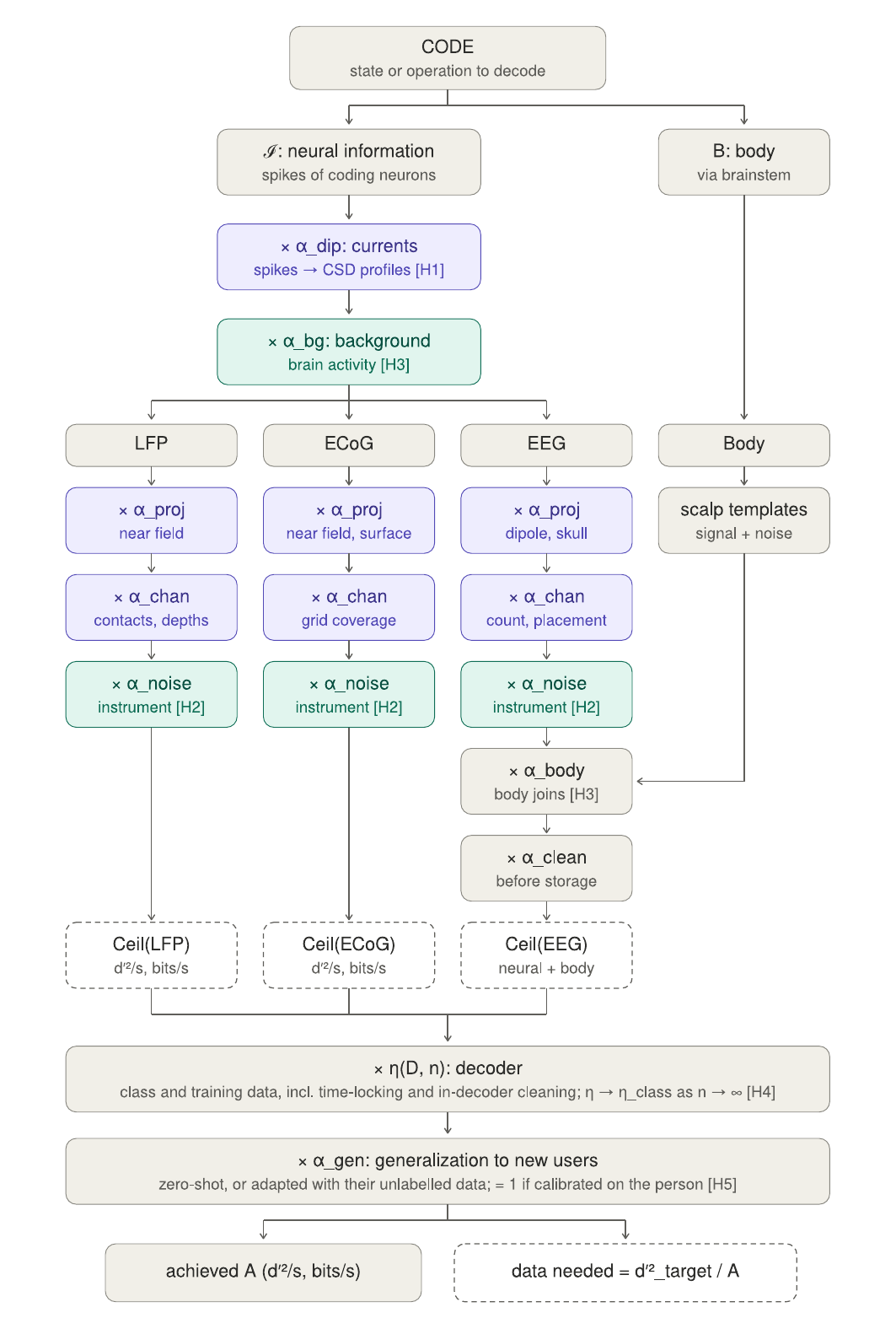}
  \caption{The neural coding information budget framework. A code (top) is carried by neurons, whose information about the code ($\Ineur$) is the reference for all later stages. Each box below multiplies the information by a factor $\mathbf{\alpha} \le $1 (signals from the body are the exception, and can add information). The neural trunk (spikes to transmembrane currents, then masking by background activity) is shared by all electrophysiological modalities; LFP, ECoG, and EEG branch off at the projection to their electrodes. For EEG, signals from the body join at the scalp. Each branch ends in a ceiling (dashed): the information available to an ideal decoder calibrated on that person. Generalization to new people and decoder efficiency then determine the information achieved in practice, and the amount of data needed.}
  \label{fig:framework}
\end{figure}

Figure \ref{fig:framework} depicts the information decoding budget framework, and the text below describes each component.

% figures/framework.pdf is converted from ephysbudget/Framework.svg (run in ephysbudget/):
%   inkscape Framework.svg --export-type=pdf --export-text-to-path \
%            --export-filename=papers/decbudget/figures/framework.pdf

\paragraph{Neural information ($\Ineur$).} $\Ineur$ is the information about the code in the spike trains of the neurons that carry it, which an ideal observer could decode with access to every relevant neuron and knowledge of how each neuron's firing rate differs between states. Because spiking is stochastic, any given neuron provides noisy evidence over short periods of time. We assume that this variability is independent across neurons, so that $\Ineur$ grows in proportion to the number of coding neurons and becomes essentially perfect for codes spread over many neurons. This makes $\Ineur$ an idealized reference: correlations between neurons that mimic the code (information-limiting correlations) would instead make it saturate \citep{morenobote2014}.

\paragraph{From spikes to currents ($\adip$, \hyp{H1}).} Electrodes do not record spikes; they record the extracellular fields of transmembrane currents, mostly synaptic, summed over neurons around the electrode tip weighted by distance \citep{henze2000}. The first factor measures what is lost when individual spike trains are pooled into the current profiles across cortical depth at each cortical location, including the intrinsic fluctuations (shot noise) that are present regardless of the code. Pooling discards neuron identity and temporally low-pass filters the population response. The details of cell morphology and synapse placement do not affect this factor, as long as different neural populations produce distinguishable current profiles across depth.

\paragraph{Background activity ($\abg$, \hyp{H3}).} The code is embedded in ongoing brain activity, including the $1/f$ power spectrum and spatial correlations. This ``neural noise'' cannot be reduced by better hardware. Because the ideal observer already models the background optimally, its loss cannot be recovered by analysis either; only recordings closer to the sources, or brain states with less background activity, reduce it.

\paragraph{Projection to the measurement surface ($\aproj$, \hyp{H1}).} The currents are projected to an idealized, densely sampled field on the measurement surface: the tissue around the contacts for LFP (intracortical arrays or laminar probes), the cortical surface for ECoG, and the scalp for EEG. For EEG, this step collapses each column's current profile into a single dipole and spreads it through the skull, which acts as a spatial low-pass filter. Signals from nearby sources with opposite orientations partly cancel. How the loss between the background stage and the electrodes is split between this factor and the next depends on how the idealized dense field is defined; their product hardly does.

\paragraph{Electrodes ($\achan$, \hyp{H1}).} Real recordings sample the field at a finite number of electrodes. This factor compares the actual montage (e.g., 16 vs. 256 electrodes) with the idealized dense field. Unlike the losses at projection, losses here are recoverable with more, better-placed, or higher-quality electrodes.

\paragraph{Instrument noise ($\anoise$, \hyp{H2}).} Amplifier and electrode-skin noise, with presets for wet, dry, and intracranial electrodes. Better hardware can recover some of this loss.

\paragraph{The body ($\abody$, $\aclean$, \hyp{H3}).} Electrical signals from muscle activity, blinks, eye movements, and heart beats sum onto the EEG signal. These $\alpha$ parameters are relevant because post-cleaned data cannot carry more information than the pre-cleaned data (the data-processing inequality) \citep{cover2006,zamir1998}. On the other hand, body signals that are related to the decoded state (e.g., a facial expression that accompanies an emotion, eye movements that accompany attention) add non-neural information that increases decodability, thus pushing $\abody>1$.

\paragraph{The ceiling.} The product of the factors is the decodability ceiling for a modality. For example, the EEG decodability ceiling is
\begin{equation}
  \Ceil = \Ineur \cdot \adip \cdot \abg \cdot \aproj \cdot \achan \cdot \anoise \cdot \abody \cdot \aclean
\end{equation}
The ceiling is a property of the recording and the assumptions about the code; it is not constrained by any particular decoding algorithm. It is a bound within the model class: codes that differ in mean activity, Gaussian noise, and an observer that knows when each event occurs.

\paragraph{Decoder efficiency ($\eta$, \hyp{H4}).} A decoder recovers a fraction $\eta$ of the information available to it. This fraction separates into what the decoder class could achieve with unlimited data ($\etaclass$) and the loss from finite training data ($\etadata$), which vanishes as the amount of data grows.

\paragraph{Generalization ($\agen$, \hyp{H5}).} Finally, a decoder applied to a new person loses information, because anatomy, the precise location of the code, skull thickness, scalp and hair state, and electrode placement differ between people. Here, $\agen$ is the zero-shot generalization of a decoder trained on other people and applied to a new person without any of their data; decoders adapted to a new person's unlabelled data are left for future work (Discussion).

\paragraph{Achieved information and data needed.} The information a decoder actually extracts is:
\begin{equation*}
  A = \Ceil \cdot \agen \cdot \eta
\end{equation*}
in units of $\dsq$ per event or per second (those are equivalent beceause we assume that each "event" lasts one second). For a persistent state, the recording time needed to reach a target accuracy is the target $\dsq$ divided by $A$. This product treats $\agen$ and $\eta$ as independent; in practice, pooling data across people raises $\eta$, because it provides more training data, at a cost in $\agen$. This is relevant for BCI and policy, because a state that is decodable in principle but needs 100s of hours of data per person carries a different risk, clinical, and economic profile than one that needs a few seconds.

\Cref{tab:factors} summarizes the factors, the explanation each one tests, and what would recover the information it loses.

\begin{table}[t]
  \centering
  \small
  \caption{Factors of the information budget. Each $\alpha$ term reduces the maximum possible decodable signal.}
  \label{tab:factors}
  \begin{tabular}{@{}llp{0.36\textwidth}p{0.28\textwidth}@{}}
    \toprule
    Factor & Tests & Information lost to & Recovered by \\
    \midrule
    $\adip$   & \hyp{H1}  & pooling of neurons into currents, imperfect synchrony, shot noise & recording spikes directly \\
    $\abg$    & \hyp{H3}  & ongoing brain activity unrelated to the code & not by analysis \\
    $\aproj$  & \hyp{H1}  & dipole collapse, volume conduction, skull filtering, cancellation & a different modality \\
    $\achan$  & \hyp{H1}  & finite number, spacing, and coverage of electrodes & more or better-placed electrodes \\
    $\anoise$ & \hyp{H2}  & amplifier and electrode noise & better hardware \\
    $\abody$  & \hyp{H3}  & body noise (or gain from code-related body signals) & sensors like EOG, EMG, and ECG; camera \\
    $\aclean$ & \hyp{H3}  & removal of body signals before storage & sharing raw (pre-cleaned) data \\
    $\agen$   & \hyp{H5}  & differences between people & calibration data for new individuals \\
    $\eta$    & \hyp{H4}  & decoder class and finite training data & better algorithms; more data \\
    \bottomrule
  \end{tabular}
\end{table}

% > ------ INFO-BUDGET FRAMEWORK ------ < %

% > ------ RESULTS ------ < %
\section{Results}
Here we explore the framework with simulations; details are in \cref{sec:methods}. We begin with an optimistic scenario to show what a budget looks like, and then explore each of the hypotheses. The absolute values in these simulations depend on the parameters, in particular on the strength of the code, which was not calibrated against data. We therefore describe the patterns and the comparisons between recording setups, which are more robust than the values themselves (see \textit{Reading the numbers} below).

\subsection{First demo: rosy but realistic}
\begin{figure}[H]
  \centering
  \includegraphics[width=\textwidth]{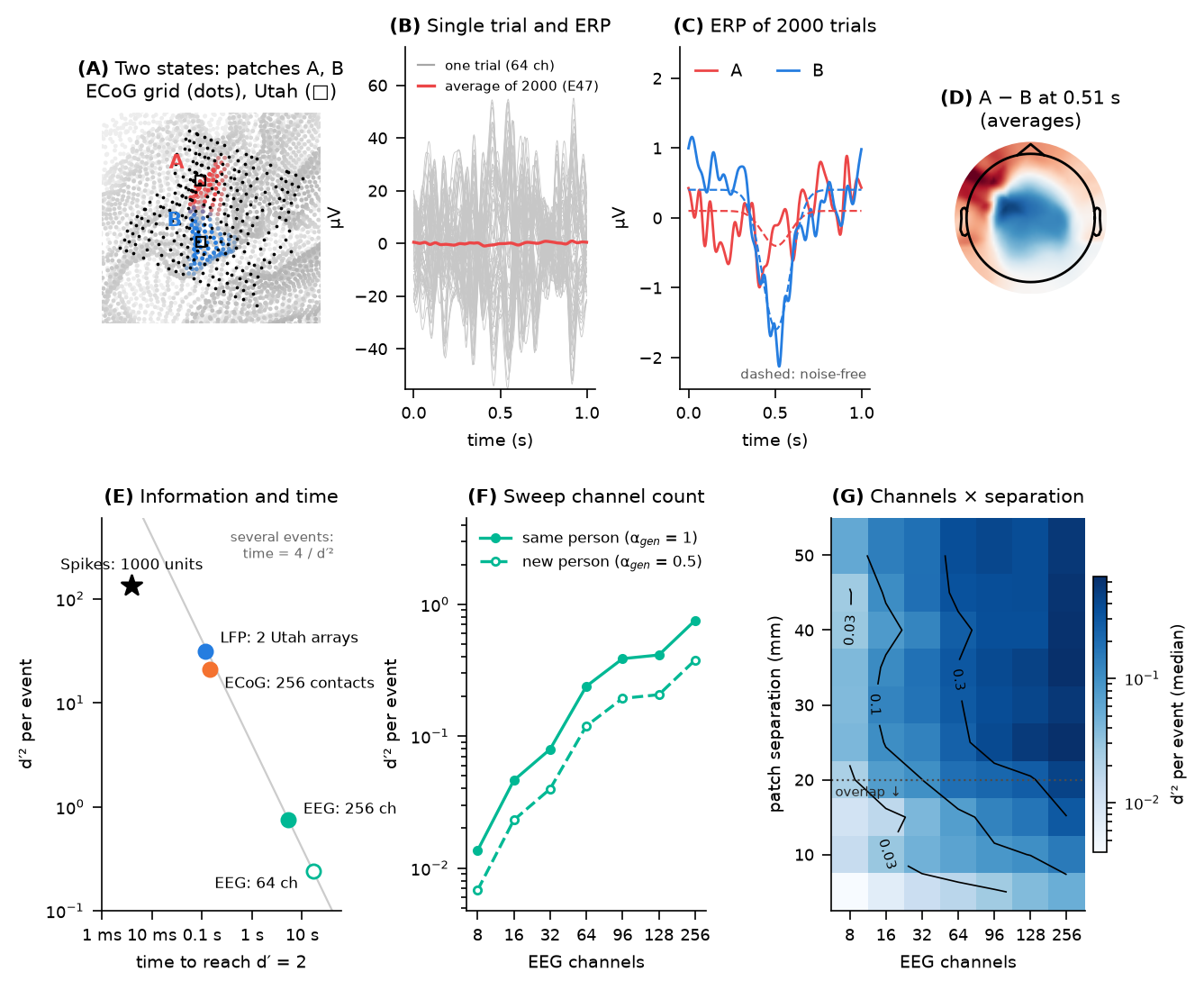}
  \caption{An illustrative simulation of the decoding information budget from spikes to EEG. (A) States \textit{A} (red) and \textit{B} (blue), each a 10~mm-radius patch of left ventral sensorimotor cortex, 20~mm apart. Dots, contacts of a 256-channel ECoG grid; squares, two Utah arrays. (B) One trial of 64-channel EEG for state \textit{A} (gray), and the average of 2000 trials at the channel with the largest difference between states (red). (C) Averages of 2000 trials of each state at that channel; dashed, noise-free responses. Traces in (B) and (C) are low-pass filtered at 20~Hz for display. (D) Topography of the difference between the averages at the peak. (E) Information per coding event ($\dsq$) against the time needed to reach $\dprime = 2$ (84\% correct) for five recording setups. (F) EEG information against the number of channels, for a decoder calibrated on the person ($\agen = 1$) and one that transfers half the information to a new person ($\agen = 0.5$). (G) EEG information (median over 12 placements of the pair) against channel count and patch separation; contours at $\dsq = 0.03$, $0.1$, and $0.3$. Below 20~mm (dotted line) the patches overlap within their 10~mm radii (the radius is where the participation weight falls to one half; their tapered edges overlap up to 30~mm).}
  \label{fig:example}
\end{figure}

Imagine a simple decoding problem (\cref{fig:example}A) involving two mental states, \textit{A} and \textit{B}. Each activates a patch of cortex roughly 2~cm across in left ventral sensorimotor cortex, and the two patches are 2~cm apart. In each patch, $10\%$ of the roughly 30 million excitatory neurons (3 million coding neurons per patch) carry the code. The data arrive as one event per second. In an \textit{A} event, the coding neurons of patch \textit{A} raise their firing rates by up to 5 spikes per second (sps), following a Gaussian time course that peaks in the middle of the event and lasts about 200~ms, while patch \textit{B} stays at its baseline rate; a \textit{B} event is the mirror image. Background activity continues throughout. Recordings assume wet electrodes, no muscle or eye artifacts, and a decoder that knows everything about the signal and the noise, including when each event occurs.

The decoder's task is to tell which state occurred, and there are two versions of this task. In the first, the state can change from one event to the next, and the decoder must classify each event on its own, as a BCI does with each command; the relevant measure is the accuracy on a single event. In the second, the state persists over many events, for example a sustained mental state or a block of trials in an experiment; the evidence from successive events then accumulates, and the relevant measure is the recording time needed to reach a given accuracy.

Despite the optimistic recording scenario, the single-trial EEG data look like noise (\cref{fig:example}B): the code contributes around one \textmu V at the best electrode, while the background activity fluctuates by tens of \textmu V. The average over 2000 trials at one channel (red line in panel B) is barely visible on the scale of a single trial. Plotted on its own scale (\cref{fig:example}C), the average follows the noise-free response fairly closely, and the difference between the two states has a clear topography (\cref{fig:example}D).

A multivariate decoder uses the spatial pattern over the scalp, and the ideal observer knows the true spatial structure of the noise. \Cref{fig:example}E shows the information ($\dsq$ per event) for five recording setups. Recorded spikes, LFP from two Utah arrays (one in each patch), and a 256-contact ECoG grid over both patches all classified nearly every single event correctly. EEG was in a different regime: even with 256 channels, a single event was classified only somewhat better than chance (about two in three correct), and reaching $\dprime = 2$ (84\% correct) for a persistent state took several seconds of events; with a standard 64-channel cap it took about three times longer. Between the intracranial recordings and the scalp, the information fell by about 1.5--2 orders of magnitude, and the neurons themselves carried many orders of magnitude more than any recording.

The horizontal axis of \cref{fig:example}E converts information into recording time for a persistent state. Over independent events, $\dsq$ adds, so reaching $\dprime = 2$ ($\dsq = 4$) takes $4/\dsq$ events, which at one event per second is $4/\dsq$ seconds (gray line, on which the two EEG setups lie). Setups that reach $\dprime = 2$ within a single event are placed at the shortest part of the event that suffices: a few milliseconds of the response for spikes and about a tenth of a second for LFP and ECoG (Methods).

Information grew steeply with the number of EEG channels (\cref{fig:example}F), about 50-fold from an 8-channel consumer headset to a 256-channel research net, so that a decision that takes seconds of data with the dense net takes minutes with the headset. The dashed line shows what happens when the decoder is trained on other people and applied to a new person. Here we simply assumed that half of the information transfers ($\agen = 0.5$), which doubles the required recording time; in later sections, $\agen$ is computed rather than assumed.

\Cref{fig:example}G maps the information as a function of the number of channels and the distance between the two patches (each cell is the median over 12 placements of the code). Information grows quickly as the patches move apart, and channel density can offset a small separation: in this example, patches 5~mm apart recorded with 256 channels were about as decodable as patches 25~mm apart recorded with 8 channels. The exact values depend on the assumptions of the simulation, but the trade-off between the spatial separation of a code and the density of the electrodes should hold generally.

\paragraph{Reading the numbers.} Three properties of the simulation determine how far the numbers in this paper can be taken at face value.
\begin{itemize}
  \item \textit{The strength of the code.} The model is linear, and the noise does not depend on the code, so the information of every field recording grows with the square of the code's strength, $(p\,\Delta r)^2$, where $p$ is the fraction of coding neurons and $\Delta r$ their rate change (\cref{fig:physics}B). Doubling either quadruples the EEG information and divides the recording time by four. The noise was calibrated to resting EEG, but the strength of the code was not, so absolute information, recording times, and the ratios between field recordings and spikes or neurons all inherit this uncertainty. Ratios between field modalities, montages, and electrode types do not depend on the strength of the code, and are the more robust results.
  \item \textit{The field per spike.} How much current each spike produces comes from the example network of the transfer kernels \citep{hagen2022}. In this network, excitatory and inhibitory cells produce very different fields (next section), and the synaptic input that drives the code, which produces currents of its own, is not modelled.
  \item \textit{The neural reference.} $\Ineur$ is an idealized quantity: it assumes independent neurons and an observer that knows which neurons carry the code. It grows linearly with the number of coding neurons, whereas the field information grows with its square, so the loss from neurons to currents is roughly the fraction of coding neurons ($\adip \approx p$). Ratios to $\Ineur$ show the scale of the losses and can change with different code strengths.
\end{itemize}

\subsection{H1: Physics}
\Cref{fig:physics,fig:extent} focus on how the physics of the measurement shrinks the information available for decoding: the geometry of the code (the separation of the two states, the proportion and type of coding cells, their spatial extent, and their location in the cortical folding), and the number and placement of electrodes. Unless stated otherwise, the code is the one from \cref{fig:example}, with wet EEG electrodes and no body signals.

\paragraph{Code geometry.} The separation of the two patches mattered more for EEG than for intracranial recordings (\cref{fig:physics}A). Once the full-weight cores of the two patches no longer overlapped, spikes, LFP, and ECoG were close to their plateau and decoded single events reliably. EEG kept improving up to larger separations before it levelled off, still well below ECoG, and the fewer the electrodes, the larger the separation they needed.

\paragraph{Which cells carry the code.} The information in LFP grew with the square of the fraction of coding cells (\cref{fig:physics}B). For recorded spikes the growth was closer to linear, because each recording site pools only five neurons, of which rarely more than one contributes to the code. 

We next explored whether E vs. I cells carry the code. In the kernel network, a spike of an inhibitory interneuron produces a much larger dipole in the pyramidal cells it contacts than an excitatory spike, consistent with findings that inhibition dominates the LFP \citep{telenczuk2017}. Thus, although I cells are $8\times$ less numerous, a code carried by the same fraction of them gave every field recording one to two orders of magnitude more information than the excitatory code, and recorded spikes, which count cells rather than currents, less. A code carried by both E and I cells reached $\dprime = 2$ within a single event even with 64-channel EEG. In this network, the E and I fields add, so the excitatory-only code that we use elsewhere is the most pessimistic choice for EEG. The proportion of E and I cells that carry a code is extremely difficult to ascertain in empirical data, and therefore is the largest uncertainty in the numbers of this paper.

% Figure 3 fills a page; its caption continues on the next page.
\begin{figure}[p]
  \centering
  \includegraphics[width=\textwidth,height=0.93\textheight,keepaspectratio]{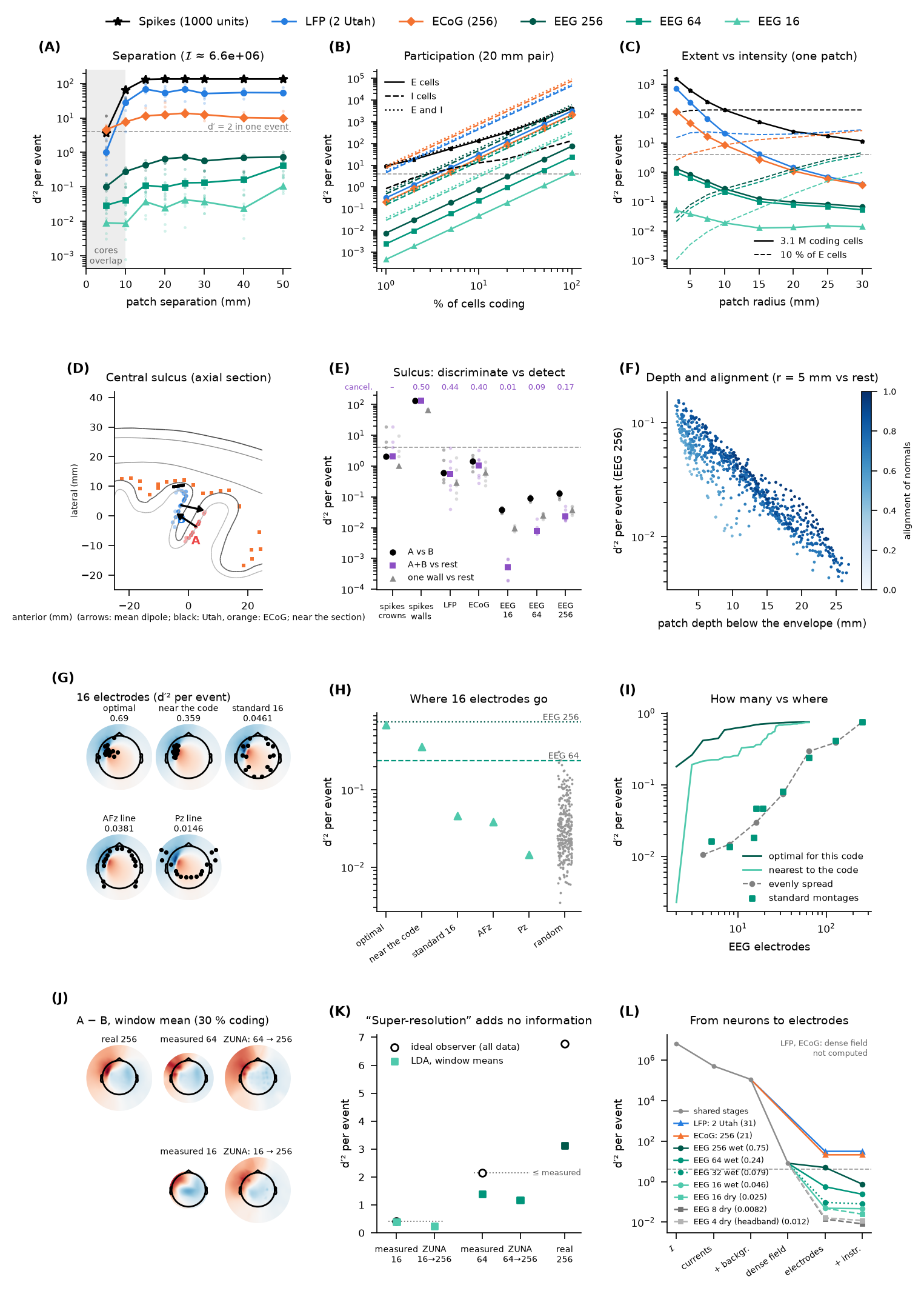}
  \caption{Physics of the budget (\hyp{H1}). Legend on next page.}
  \label{fig:physics}
\end{figure}
% [tp]: a caption-only float is too short for a float page of its own
% (\floatpagefraction), so [p] alone sent it to the end of the document.
\begin{figure}[tp]
  \ContinuedFloat
  \caption[]{Physics of the budget (\hyp{H1}). Information ($\dsq$ per coding event; ideal observer, wet electrodes, no body signals) for recorded spikes (1000 multi-unit sites), LFP (two Utah arrays), ECoG (256 contacts), and 16-, 64-, and 256-channel EEG. Dashed gray lines mark $\dprime = 2$ in one event. (A) Separation of the two code patches ($r = 10$~mm) along the cortex; lines are medians over six placements (dots). Below 10~mm the full-weight cores of the patches (radius 5~mm) overlap. (B) Percentage of excitatory (E, solid), inhibitory (I, dashed), or both (dotted) cells that carry the code (20~mm pair). (C) A single patch against no activity, as a function of patch radius, with a fixed number of coding cells (solid; 3.1 million) or a fixed fraction (dashed; 10\% of E cells); expanded in \cref{fig:extent}. (D) Axial section through the central sulcus (pial and white surfaces, skull, and scalp of \textit{fsaverage}) with two facing wall patches (\textit{A}, \textit{B}; $r = 5$~mm), their mean dipole directions (arrows), and the contacts within a few millimeters of the section: a Utah array on a neighboring gyral crown (black) and the ECoG grid on the cortical surface (orange). (E) Discriminating \textit{A} from \textit{B} (circles), detecting both together (squares), or detecting one wall (triangles), median of six sulcal pairs (small dots). Numbers above the axis give the cancellation index, $\dsq_{A+B} / (\dprime_A + \dprime_B)^2$: 1 if the two fields add, 0 if they cancel, 0.5 for two equal signals on separate electrodes. Spikes are recorded at the gyral crowns (Utah arrays) or in the walls themselves. (F) 256-channel EEG information of 707 patches ($r = 5$~mm), one at each vertex of the region of interest, against depth below the cortical envelope; color, alignment of the cortical normals within the patch (1 for flat cortex). (G) Five placements of 16 electrodes on the topography of the code difference. (H) Information of these sets (triangles) and of 300 random sets of 16 electrodes (gray), with the 64- and 256-channel values for reference. (I) Information against the number of electrodes. (J) Topographies of the difference between states (window means, code with 30\% of E cells) for real 256-channel EEG, the 64 or 16 measured channels, and 256 channels inferred from them by ZUNA1.1. (K) Information of measured, inferred (ZUNA), and real channels: ideal observer (open circles) and a shrinkage LDA decoder on window means (squares); dotted lines mark the ideal observer of the measured channels, which no function of them can exceed. (L) The budget for practical setups, from neurons ($\Ineur$) to the recorded signal with instrument noise, for the code of \cref{fig:example}. The dense intracranial fields were not computed, so the LFP and ECoG lines skip that stage. Stages shared by several setups are drawn once (gray): all setups up to the background, all EEG setups up to the dense field, and the wet and dry 16-channel setups up to the electrodes. Markers: intracranial (triangles), wet (circles), dry (squares).}
\end{figure}

\paragraph{Extent versus intensity.} Different modalities respond differently to the spatial extent vs.\ intensity of the code. When the number of coding cells is fixed, information decreases as the code spreads over a larger area (\cref{fig:physics}C), because each area of cortex then has fewer coding cells, which weakens the field and can spread the code across opposing sides of a sulcus. When instead the percentage of coding cells is fixed, a larger area increases information, because the total number of coding cells increases.

This result may seem initially counter-intuitive, so we expanded it in \cref{fig:extent}. Each panel shows the information of a single patch against no activity, as a function of the patch radius and of the percentage of E cells in the patch that carry the code. Two lines pass through the code of \cref{fig:example} (white circle). Along the dashed line, the percentage is fixed at 10\%, so a larger patch recruits more coding cells. Along the solid line, the number of coding cells is fixed, so a larger patch spreads the same cells more thinly.

For recorded spikes and LFP (\cref{fig:extent}A--B), the contours are nearly horizontal once the patch covers the array: only the density of coding cells near the electrodes matters. Spreading a fixed number of cells over a larger area therefore costs them about two (spikes) and three (LFP) orders of magnitude between the smallest and the largest patches. For EEG (\cref{fig:extent}C), the contours instead fall from left to right, so a larger patch compensates for a lower density: with a fixed fraction, EEG information grows by about two orders of magnitude between the smallest and the largest patches. Yet the contours are less steep than the fixed-count line, so concentrating a fixed number of cells is still best for EEG too, because a larger patch extends over more curved cortex, where currents cancel, and farther from the electrodes. Thus, whether a larger code helps EEG depends on whether it adds coding cells or spreads the same ones.

\paragraph{Cortical folding.} Opposite walls of a sulcus face each other, so their currents point in opposite directions (\cref{fig:physics}D). When both walls were active together, their fields largely cancelled at the scalp, and more so with fewer electrodes (\cref{fig:physics}E; cancellation index). LFP and ECoG were close to the value expected for two signals recorded by separate electrodes: their contacts see each wall mostly on its own, so the fields barely cancel. Recorded from the neighboring gyral crowns, however, the sulcal walls were hard to reach for intracranial recordings too: LFP and ECoG distinguished the two walls about two orders of magnitude less well than spikes recorded in the walls themselves, and spikes recorded on the crowns registered the code in only half of the pairs, where the tapered edge of a patch reached an array.

The same physics determines which parts of cortex are visible to EEG at all (\cref{fig:physics}F). Across 707 small patches, centred at every vertex of the region of interest, the depth below the cortical envelope and the alignment of the cortical normals within the patch together explained nearly all of the variance in the logarithm of $\dsq$. Each millimeter of depth cost roughly an eighth of the information, which amounts to more than an order of magnitude between the crowns and the deepest patches, and at the same depth, flat patches carried several times more information than strongly folded ones.

\paragraph{Electrode number and placement.} The placement of the electrodes mattered more than their number (\cref{fig:physics}G--I). A set of 16 electrodes chosen for this code captured nearly all of the information of the 256-channel net, more than a standard 64-channel cap, and as few as four well-placed electrodes already exceeded the cap. Sixteen electrodes in a standard consumer layout, or in a row across the head, captured only a few percent, and random sets of 16 electrodes spanned more than an order of magnitude. Adding electrodes evenly over the head increased the information slowly, and standard montages followed the same curve as evenly spread electrodes. These comparisons partly reflect the simulated background, which is more strongly correlated between neighboring electrodes than real EEG (\cref{fig:unrelated}B); such a background favours small groups of electrodes that subtract it locally, so with real data the advantage of optimal placement is probably somewhat smaller.

The practical implication is that small electrode counts are a fixable limitation when the location of the code is known. A device designed for one type of mental state could achieve with a handful of well-placed electrodes what a general-purpose cap achieves with many. Conversely, a 4- to 16-channel consumer device recording a code it was not designed for captures only a few percent of the information that a 256-channel research system would capture (\cref{fig:physics}L).

\paragraph{Inferring electrodes that were not recorded.} Deep-learning models can infer EEG at electrode positions that were not recorded \citep{zuna2026}. The inferred channels can look convincingly like real recordings, but they are a function of the recorded channels, so by the data-processing inequality they cannot carry more information about the code than the recorded channels do. \Cref{fig:physics}J--K illustrates this with ZUNA1.1, a 380M-parameter diffusion model trained on 3.5 million channel-hours of EEG. We gave it simulated recordings of 16 or 64 channels and asked it to infer the remaining channels of the 256-channel montage. The inferred channels resembled the true ones closely, and so did their topographies (\cref{fig:physics}J). Yet a decoder trained on the inferred 256 channels extracted less information than one trained on the measured channels alone, whereas the real 256 channels gave more than the measured 64 (\cref{fig:physics}K). The decreased performance is attributable to the added dimensions that the decoder had to learn from a finite number of training events. We ran ZUNA with fewer diffusion steps than its default and three technical adaptations (Methods); the conclusion itself follows from the data-processing inequality and does not depend on the model. The practical consequence is that the number of electrodes in a recording --- not the number of channels in a dataset derived from it --- limits what can be decoded.

\paragraph{The budget for practical setups.} \Cref{fig:physics}L summarizes the budget for the code of \cref{fig:example}. All setups share the neural trunk: pooling into currents and adding background activity. For EEG, by far the largest loss lies between the cortex and the electrodes, though the exact loss depends on how the idealized dense field is defined. Across practical EEG setups, information spanned two orders of magnitude, from a 256-channel wet net to an 8-channel dry headset. A 4-channel headband gave slightly more than the 8-channel headset because its temporal electrodes are closer to this code, a reminder that placement can outweigh count.

\begin{figure}[H]
  \centering
  \includegraphics[width=\textwidth]{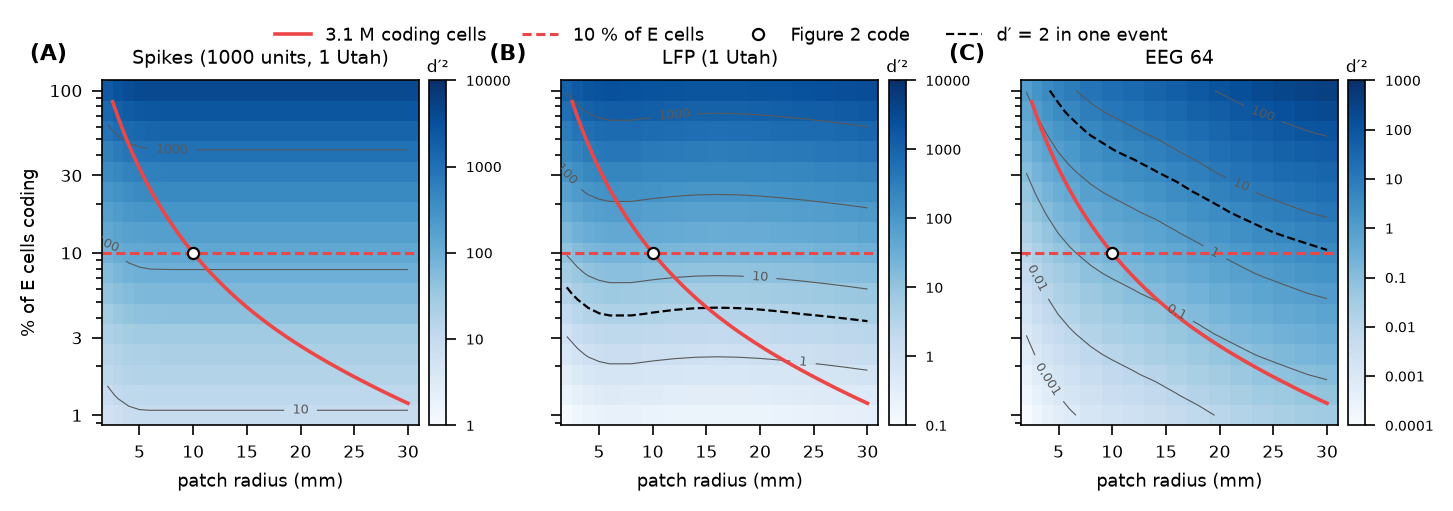}
  \caption{Extent versus intensity (\hyp{H1}). Information ($\dsq$ per coding event; color, log scale) of one patch against no activity, centered on state \textit{A} of \cref{fig:example}, as a function of patch radius and of the percentage of its excitatory cells that carry the code. (A) Spikes from 1000 multi-unit sites at one Utah array centered on the patch, (B) LFP from that array, (C) 64-channel EEG. Gray contours, powers of ten; black dashed contour, $\dprime = 2$ in one event. Red lines: a fixed fraction of 10\% (dashed) and a fixed number of 3.1 million coding cells (solid); white circle, the code of \cref{fig:example}.}
  \label{fig:extent}
\end{figure}

\subsection{H2: Measurement noise}
\begin{figure}[H]
  \centering
  \includegraphics[width=\textwidth]{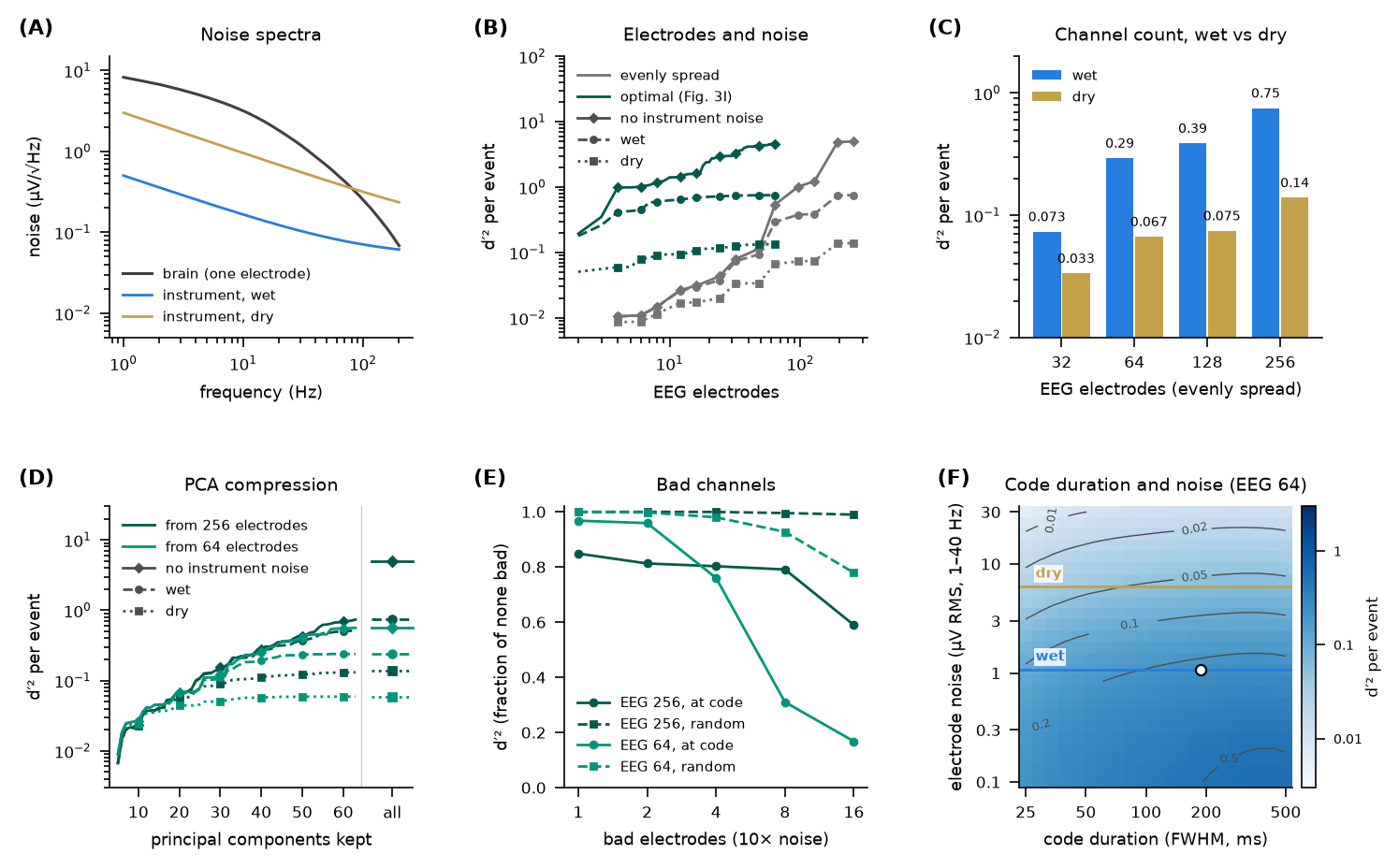}
  \caption{Measurement noise (\hyp{H2}). Code of \cref{fig:example}; ideal observer. EEG montages are subsets of the 256-channel net, each with its own average reference. (A) Noise spectra at the electrode where the code is largest: brain activity (average reference) and the instrument noise of wet and dry electrodes. (B) Information per event against the number of electrodes, evenly spread (gray) or in the optimal order of \cref{fig:physics}I (green), without instrument noise (solid, diamonds), with wet (dashed, circles), or with dry electrodes (dotted, squares). (C) Information of 32 to 256 evenly spread wet and dry electrodes (values from B). (D) Information of the first principal components of 256 (dark) or 64 (light) electrodes, without instrument noise (solid, diamonds), with wet (dashed, circles), or with dry electrodes (dotted, squares); short lines at right, all components (255 or 63). (E) Information with 1 to 16 bad electrodes (10 times the noise amplitude; wet), as a fraction of the information without them, with the bad electrodes where the code is largest (solid, circles) or at random (dashed, squares; median of 50 draws). (F) Information of 64 wet electrodes against the duration of the code (full width at half maximum of the rate change) and the amplitude of the electrode noise (wet spectrum; RMS in 1--40~Hz). Contour labels give $\dsq$; horizontal lines mark the wet and dry presets; circle, the code of \cref{fig:example}.}
  \label{fig:noise}
\end{figure}

Amplifier and electrode noise is independent at each electrode, whereas brain activity is shared by neighboring electrodes through volume conduction. This means that averaging neighboring electrodes, or spatial filters such as PCA, ICA, generalized eigendecomposition (GED), or LDA, should attenuate instrument noise relative to brain signals. The budget of \cref{fig:physics}L shows that the loss to instrument noise is negligible for intracranial recordings and small for 16-channel EEG, but substantial for dense montages: without instrument noise, 64 electrodes would give about twice as much information and 256 electrodes several times as much. Noise-free electrodes do not exist, so the practical question is how channel counts and electrode types compare at realistic noise levels, and how common processing steps affect this comparison (\cref{fig:noise}).

\paragraph{Channel count and electrode type.} At a single EEG electrode where the code is largest, instrument noise is below brain noise: wet electrodes are more than an order of magnitude below brain activity at low frequencies, and dry electrodes stay below it up to about 80~Hz (\cref{fig:noise}A).

Across electrodes, however, instrument noise changes how information grows with the number of electrodes (\cref{fig:noise}B). Without instrument noise, information kept growing as electrodes were added, whether they were spread evenly or placed optimally. With wet electrodes, the optimal curve flattened after a few electrodes, so that a handful of optimally placed electrodes gave as much as a hundred evenly spread ones. For evenly spread electrodes, more channels still helped (\cref{fig:noise}C).

\paragraph{PCA compression.} EEG data are often reduced to their first principal components before decoding. Because instrument noise is independent and equal at all electrodes, it is spread evenly over all components, whereas brain activity is concentrated in the larger components, thus boosting SNR for the first components. Indeed, instrument noise was negligible in the first 20 or so components (\cref{fig:noise}D). On the other hand, these components also carried little information about the code, because they are dominated by large, spatially smooth background activity, and the components of 256 electrodes carried no more information than the same number of components of 64 electrodes. The advantage of the dense montage appeared only when many more components were kept. Compressing dense EEG to a few principal components thus removes most of the instrument noise, but also most of the information and the advantage of the dense montage. Spatial filters that use the code, such as LDA or GED, do not have this problem; at each frequency, the ideal observer's optimal spatial filter for this code is isolated in a single component.

\paragraph{Bad channels and reference noise.} Noise shared by all electrodes, such as noise at the reference electrode, costs the ideal observer nothing, because it is removed with average referencing. Noise at individual electrodes is different (\cref{fig:noise}E). Bad electrodes, with 10 times the noise amplitude of the others (e.g., from poor contact), cost little when they fell at random in the 256-channel montage, and about a fifth of the information in the 64-channel montage. At the electrodes that carry the code, however, even a single bad electrode cost the 256-channel montage a noticeable fraction of the information, and eight bad electrodes cost the 64-channel montage most of it.

\paragraph{Code duration.} A code that lasts longer contains more spikes (the peak firing rate is fixed), so longer codes might make up for noisier electrodes. They did so only partly (\cref{fig:noise}F). Lengthening the code from a few tens of milliseconds to the code of \cref{fig:example} doubled the information, but longer codes added little, and information levelled off at a few hundred milliseconds. A longer code has its power at lower frequencies, where the brain's background activity is strongest, and partly below the 0.5~Hz lower edge of the analysis band; the same plateau occurs without instrument noise. The contours of equal information were therefore nearly flat, and with dry electrodes no code duration matched the shortest code with wet electrodes. For decoding transient codes from EEG, electrode noise therefore matters more than code duration. The same argument applies to sustained states, whose information lies close to 0~Hz, where background activity and electrode drift are largest.

\paragraph{Assumptions.} The exact values depend on the assumed amount and spectrum of the instrument noise. For simplicity, we used reasonable values instead of measurements of specific devices. For comparison, a widely used EEG amplifier chip has an input-referred noise density of about 0.02~\textmu V/$\sqrt{\text{Hz}}$ (1~\textmu V peak-to-peak between 0.01 and 70~Hz; \citealp{ti_ads1299}), about three times less than the white part of our wet preset (0.05~\textmu V/$\sqrt{\text{Hz}}$), whose total is dominated by its electrode ($1/f$) part. Non-stationary noise (motion artifacts, drifting impedance of dry electrodes) is not modelled here; it makes the noise differ between recordings and sessions, and is left for future work.

\subsection{H3: Code-unrelated activity}
\begin{figure}[H]
  \centering
  \includegraphics[width=.93\textwidth]{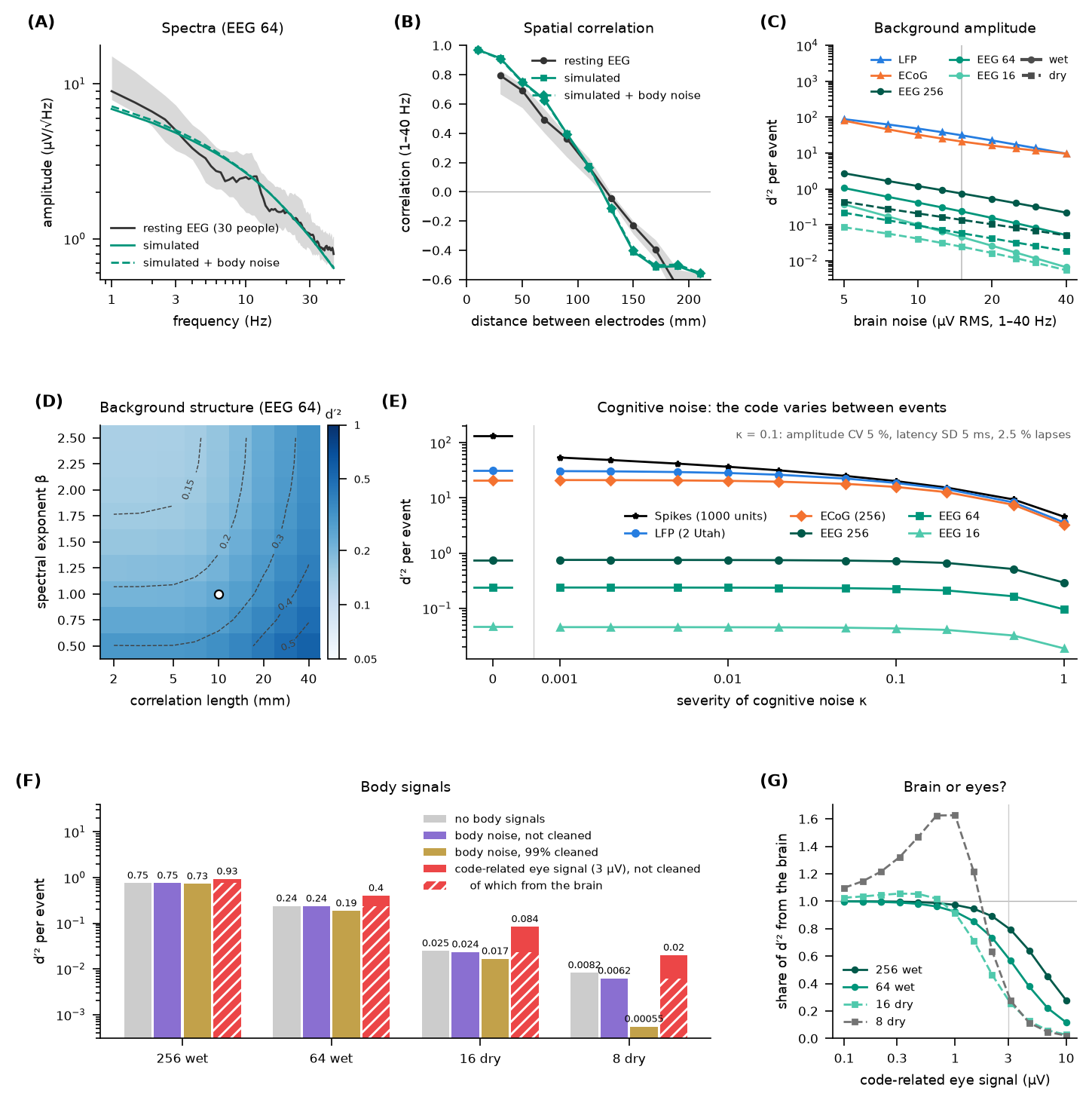}
  \caption{Code-unrelated activity (\hyp{H3}). (A) Amplitude spectra of 64-channel EEG (10-10 system, average reference; median over channels): resting EEG with eyes open (median and interquartile range across 30 people) and the simulation, without and with body noise. (B) Correlation between channels (1--40~Hz) against their distance (median over pairs in 20~mm bins). (C) Information against the amplitude of the total brain noise (RMS on the 256-channel EEG, 1--40~Hz; default 15~\textmu V, gray line) for LFP and ECoG (triangles), and EEG with wet (solid, circles) and dry electrodes (dashed, squares). (D) 64-channel EEG information against the spatial correlation length and spectral exponent of the background, at the same total amplitude; circle, default. (E) Information against the severity $\kappa$ of cognitive noise (amplitude coefficient of variation $0.5\kappa$, latency jitter $50\kappa$~ms, lapses on a fraction $0.25\kappa$ of events): accuracy-equivalent $\dsq$ of the ideal observer; $\kappa = 0$ at left. (F) Information without body signals; with code-unrelated body signals (blinks, eye movements, and muscle activity) left in; with them removed imperfectly (99\% of their power); and with a code-related eye signal (3~\textmu V; blinks and horizontal eye movements) left in. Hatched, the part that comes from the brain; note the logarithmic axis, on which the hatched part looks larger than its share (G shows the share on a linear axis). (G) The brain's share of the information (the information with the eye signal removed divided by that with it, which exceeds 1 when the eye signal cancels part of the brain signal) against the amplitude of the code-related eye signal (gray line, the amplitude in F).}
  \label{fig:unrelated}
\end{figure}

The code is embedded in activity that has nothing to do with it: ongoing brain activity, fluctuations in how the code itself is expressed from one event to the next (``cognitive noise''), and electrical signals from the body. Unlike instrument noise, this activity comes from the person rather than from the amplifier and electrodes. \cref{fig:unrelated} shows an exploration of these factors.

\paragraph{Simulated background spectra.} We compared the simulated EEG (64 channels of the 10-10 system, average reference, brain and wet instrument noise) with one minute of eyes-open resting EEG from 30 people (PhysioNet EEG Motor Movement/Imagery dataset; \citealp{schalk2004,goldberger2000}). The median channel amplitude between 1 and 40~Hz was similar to our simulation (about 16~\textmu V RMS in both), and the spectra agreed apart from the alpha peak, which we did not simulate (\cref{fig:unrelated}A). The correlation between channels fell with their distance in a similar way, reaching zero at about 125~mm and becoming negative beyond (\cref{fig:unrelated}B; negative correlations at large distances are a consequence of the average reference). At short distances, however, the simulated background was more strongly correlated than the recordings (0.91 vs.\ 0.80 at 20--40~mm), so real EEG has more locally independent activity. Thus, our simulated background, though not intended to be a physiological signal, retains the main spatial and spectral characteristics of real EEG data. Adding the body noise of \cref{fig:unrelated}F changed these comparisons little. The intracranial background was not compared with data.

\paragraph{Background amplitude.} Information depended strongly on the amplitude of the background for every field recording (\cref{fig:unrelated}C). A background three times quieter than the default increased the information several-fold for LFP, ECoG, and EEG with wet electrodes, and a louder background reduced it correspondingly. With dry electrodes, the gain from a quieter background was smaller, because instrument noise then takes over. In this model, background activity is thus not specific to the scalp: it limits intracranial recordings nearly as much as EEG. Because the ideal observer already models the background optimally, this loss cannot be recovered by analysis.

\paragraph{Background structure.} At the same total amplitude, the spatial and spectral structure of the background mattered less (\cref{fig:unrelated}D): across a wide range of correlation lengths and spectral exponents, the information of 64-channel EEG stayed within a factor of two of the default. Background correlated over long distances is easier to separate from the code, because it resembles a common signal that a spatial filter can subtract. Steeper spectra reduced information, because at the same total amplitude they put more power at the low frequencies where this code has its power.

\paragraph{Cognitive noise.} A real participant does not produce the same neural code on every event. We modelled three forms of variability: the amplitude of the code varies from event to event, its timing varies (latency jitter shared by all coding neurons), and on some events the code is absent altogether (lapses of attention). A single severity $\kappa$ scales all three; at $\kappa = 0.1$, for example, the amplitude varies by 5\%, the latency by 5~ms, and 2.5\% of events are lapses. The data are then no longer Gaussian, so we computed the ideal observer directly, by simulating events and marginalizing the likelihood over amplitude, latency, and lapses (Methods). We report its accuracy on single events, expressed as the $\dsq$ that gives the same accuracy for Gaussian data.

Cognitive noise affected single-event decoding very differently across recording methods (\cref{fig:unrelated}E). Recorded spikes lost most of their single-event information already at mild severity, LFP and ECoG lost less, and EEG almost nothing. Lapses caused almost all of this loss; amplitude and latency variability alone cost little. The reason is that no observer can classify an event that carries no code, so a fraction $p$ of lapses caps the accuracy on single events at $1 - p/2$, however good the recording. Setups whose accuracy is near this cap (spikes) lose the most, and setups far below it (EEG) lose little. Latency jitter makes part of the response non-phase-locked. A linear decoder of the time-locked data misses that part, which could be recovered from power or windowed covariance; here it was small (the linear decoder came close to the ideal observer at every severity), because the code is slow compared with the jitter. What the ideal observer itself loses to jitter cannot be recovered by any decoder.

\paragraph{Body signals.} Signals from the eyes and muscles are much larger than the code at the scalp (here 3 to 20~\textmu V at the electrode where each is largest). For simplicity, we modeled body signals as stationary, Gaussian, and with fixed topographies, which is a favorable case for leaving them in the data (we used more realistic settings in the next section). We compared three cases (\cref{fig:unrelated}F):
\begin{enumerate}
  \item Body signals are unrelated to the code and are left in the data. This cost the ideal observer little for dense montages and more for few electrodes (a quarter of the information for 8 dry electrodes). Each body signal has a fixed scalp topography, so the ideal observer discounts it at the cost of a few spatial dimensions. A decoder can learn to do the same, given enough training data (\hyp{H4}); real body signals are less favourable, because their topographies and amplitudes vary over a recording.
  \item As above, but the body signals are removed imperfectly before decoding (99\% of the power of each removed, by projecting out slightly wrong topographies). This cost more than leaving the body signals in, because cleaning also removes the brain signal in the removed dimensions. The cost grew with fewer electrodes, because the removed dimensions are then a large part of all dimensions: removing six topographies from 8 electrodes left little information. A practical pipeline would remove fewer components from so few electrodes, so this is an upper bound for few-channel devices. The cost also depends on where the code projects to the scalp.
  \item The body signals are related to the code, here eye blinks and horizontal eye movements that differ by 3~\textmu V between the two states (with the time course of the code), and are left in. This increased the information, but much of it came from the eyes: the brain's contribution fell below half at eye signals of a few \textmu V, and at smaller eye signals for fewer electrodes (\cref{fig:unrelated}G). With 8 dry electrodes, small eye signals even reduced the information: with so few electrodes, an eye signal that partly opposes the brain signal at the same electrodes can cancel it. Decoders of few-channel EEG are therefore the most likely to decode the eyes rather than the brain.
\end{enumerate}

\subsection{H4: Decoder efficiency}
\begin{figure}[H]
  \centering
  \includegraphics[width=\textwidth]{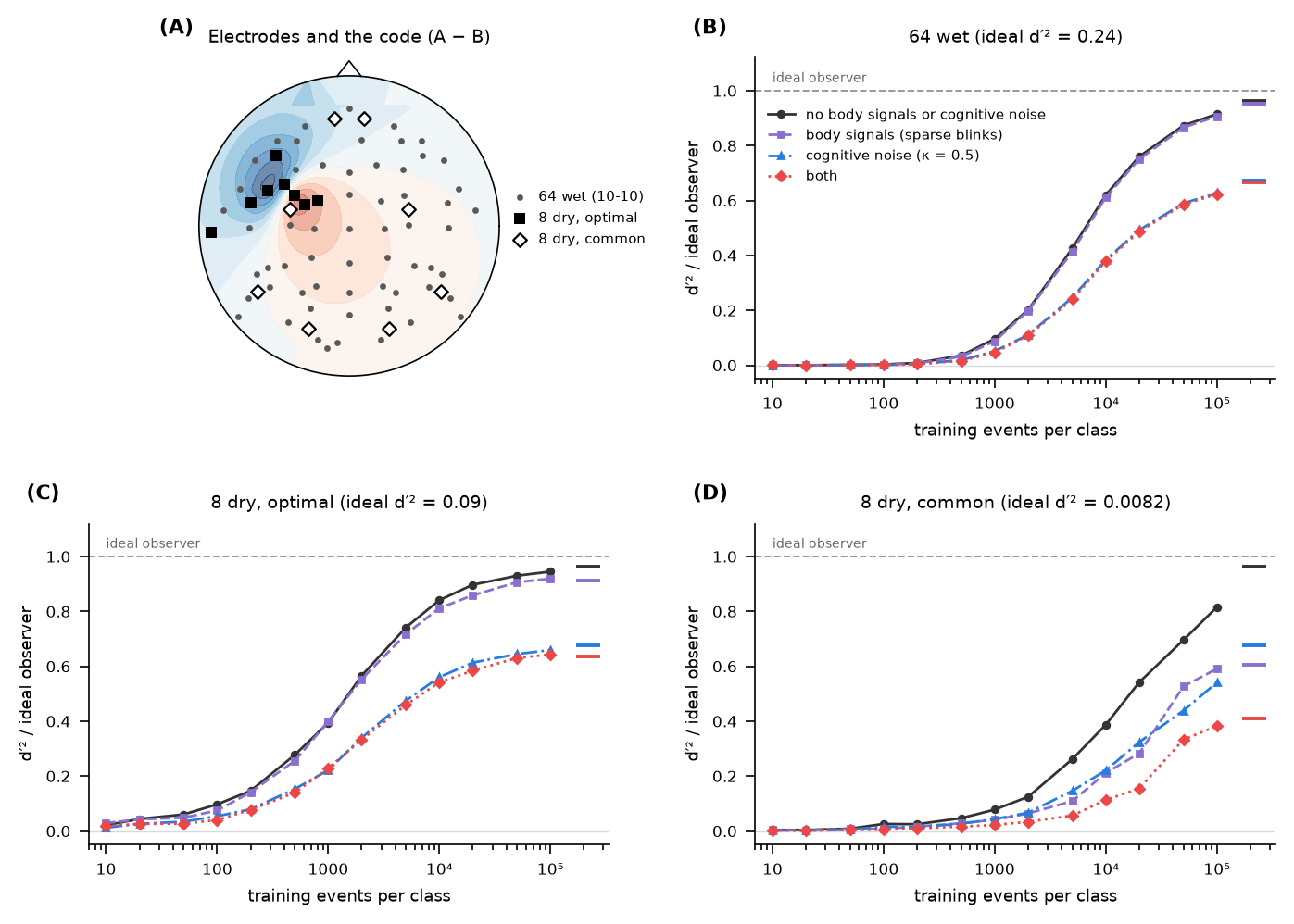}
  \caption{Decoder efficiency (\hyp{H4}). (A) Electrode positions and code difference. (B--D) Accuracy-equivalent $\dsq$ of held-out events against the number of training events per class (mean over repeated training sets), relative to the ideal observer without body signals or cognitive noise (dashed line; its $\dsq$ in the title), without body signals or cognitive noise, with body signals (sparse eye blinks and Gaussian eye-movement and muscle noise), with cognitive noise ($\kappa = 0.5$), or with both. Short lines at right, LDA with unlimited training data. At one event per second, 1000 events per class is 33~min without breaks.}
  \label{fig:decoders}
\end{figure}

The ideal observer provides an upper bound, whereas practical decoders learn from limited training data. For the codes in this paper, which differ in mean activity under Gaussian noise, the optimal decoder is linear (\cref{sec:framework}), so \hyp{H4} here reduces to how efficiently a decoder learns from finite data. We used LDA with shrinkage \citep{ledoit2004} on the mean of each channel in ten 100~ms windows per event, for three setups (\cref{fig:decoders}A): 64 wet electrodes (common research EEG), and 8 dry electrodes (consumer EEG) either at the best positions for this code or in a common consumer layout. Besides the amount of training data, we varied cognitive noise ($\kappa = 0.5$; \cref{fig:unrelated}E) and body signals, now with more realistic eye blinks: sparse and large, and therefore far from Gaussian, plus the Gaussian eye-movement and muscle noise of \cref{fig:unrelated}F. Performance is the single-event accuracy of held-out events, expressed as $\dsq$ relative to the ideal observer without cognitive noise or body signals.

\paragraph{Training data.} With unlimited training data, LDA came close to the ideal observer in all three setups (the rest is lost by averaging within the 100~ms windows), but approaching this limit took a lot of data (\cref{fig:decoders}B--D). Reaching half of the limit took thousands of events per class, corresponding to roughly one to several hours of data at one event per second. The data needed grew with the number of features and shrank with the information per event, as small-sample theory for linear classifiers predicts \citep{raudys1980}. Consequently, with moderate amounts of training data, the 8 optimally placed dry electrodes decoded better than 64 wet electrodes, although their ideal observer had only about a third of the information. These amounts apply to a standard decoder that knows nothing about the structure of the code. Decoders that exploit structure, for example spatial filters fitted to the expected topography or covariance models that are separable in space and time, need less data, so the efficiencies here describe a common baseline rather than the best achievable.

\paragraph{Cognitive noise and body signals.} Cognitive noise cost about a third of the information at every amount of training data and slowed learning somewhat. Blinks have a fixed topography, so a decoder learns to ignore them with sufficient training data (here, several thousand events; \cref{fig:decoders}B--C). A common consumer layout with two electrodes on the forehead lost much more to blinks and cognitive noise, and reached about a tenth of its ideal observer even with several hours of training data.

\subsection{H5: Generalization}
\begin{figure}[H]
  \centering
  \includegraphics[width=\textwidth]{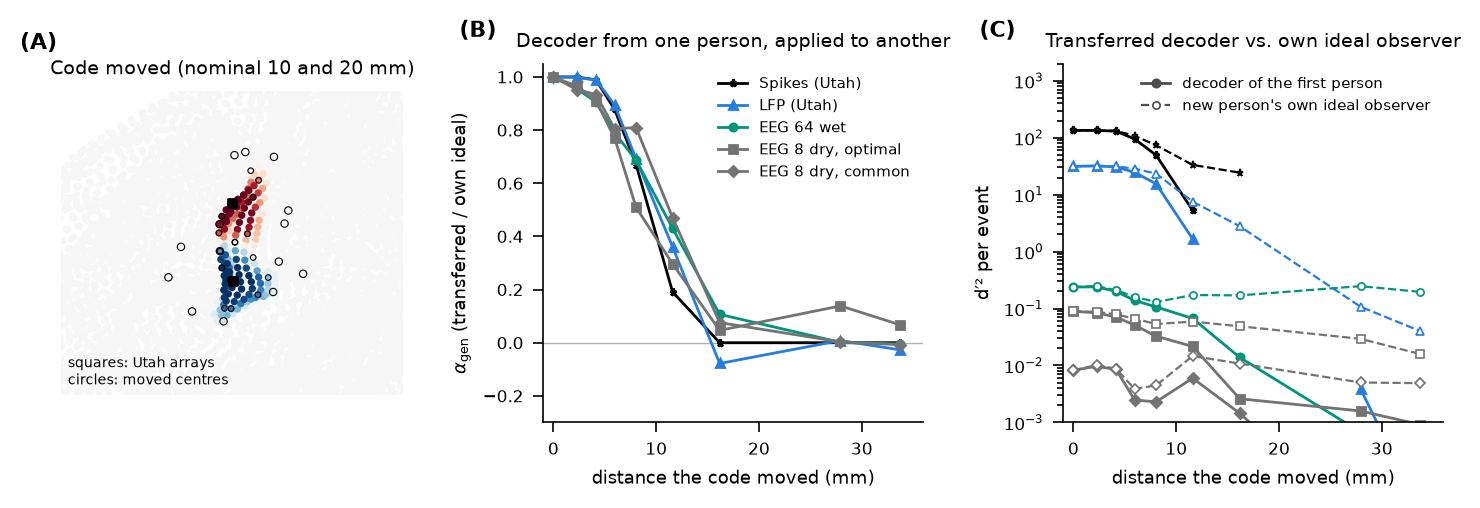}
  \caption{Generalization (\hyp{H5}). The ideal linear decoder of the code of \cref{fig:example} (unlimited training data) applied to the same code moved along the cortex, with the electrodes in place; no body signals or cognitive noise. (A) The code, the shifted centers of 10 and 20~mm in eight directions (circles), and the two Utah arrays (squares). (B) $\agen$, the information of the transferred decoder relative to the new person's own ideal observer (median over directions), against the median distance the patch centers moved. (C) Information of the transferred decoder (solid, filled markers) and of the new person's own ideal observer (dashed, open markers); missing points are at or below zero.}
  \label{fig:generalization}
\end{figure}

A decoder trained on one person is often applied to another. Even if two people use the same neural code, its location on the cortex can vary by centimeters. We fitted the ideal linear decoder to the code of \cref{fig:example} (unlimited training data), moved both patches of the code along the cortex in eight directions, and applied the same decoder, with the electrodes at the same place, to the moved code (\cref{fig:generalization}A). $\agen$ is the information of the transferred decoder relative to the new person's own ideal observer (\cref{eq:agen}; negative when the decoder's output flips sign). For an implant, the same calculation describes an array that sits at a different place relative to the code.

Shifts of a few millimeters cost little, shifts of about 8~mm cost roughly a third of the information, and after shifts of about 16~mm almost nothing transferred (\cref{fig:generalization}B). The direction of the shift also matters around curved regions of cortex with different orientations, which therefore can have very different EEG topographies. For EEG, the new person's own information stays about constant, so recalibration recovers it, whereas an implant loses it as the code moves away from the array (\cref{fig:generalization}C).

\begin{figure}[H]
  \centering
  \includegraphics[width=\textwidth]{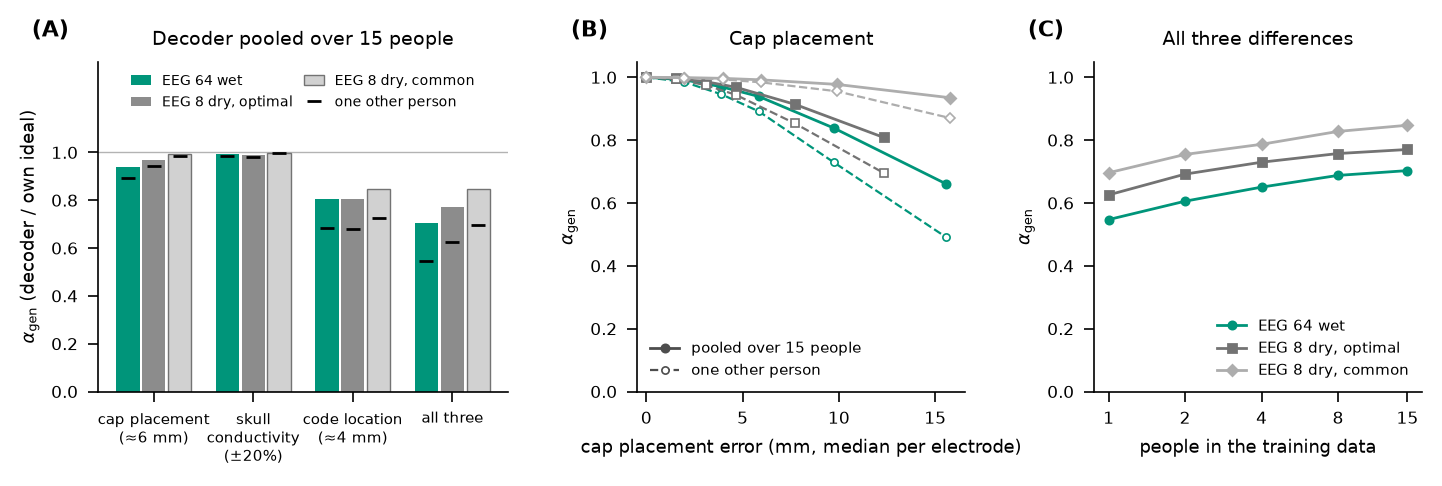}
  \caption{Decoders pooled across people (\hyp{H5}). Sixteen simulated people differ from the template in cap placement, skull conductivity, and the location of the code. Each person is decoded with the ideal linear decoder for the other people's data (unlimited training data; pooled LDA), without labelled data from that person; $\agen$ is relative to each person's own ideal observer. (A) $\agen$ by difference for a decoder pooled over 15 people (bars) and the decoder of one other person (dashes); numbers under the labels are median displacements of the electrodes (64 wet) and of the code. (B) $\agen$ against the median displacement of the electrodes for cap rotations with SD 1--$8^\circ$, pooled over 15 people (solid) or from one other person or session (dashed). (C) $\agen$ with all three differences against the number of people the decoder was trained on (1 = one other person; mean over 20 random training sets).}
  \label{fig:pooled}
\end{figure}

In practice, decoders are often trained on many people, and people differ in more than the location of the code. We simulated 16 people who differed from the template in cap placement, skull conductivity, and the location of the code, each alone and all three together, and applied to each person a decoder trained on the others, again with unlimited training data (\cref{fig:pooled}). Skull conductivity hardly mattered for transfer, although it changed how much information a person had.

The location of the code mattered most, and with all three differences, a decoder pooled over 15 people transferred roughly three quarters of each person's information (\cref{fig:pooled}A); the common 8-electrode layout transferred the largest fraction, but of far less information (\cref{fig:decoders}). Pooling helped: the decoder of a single other person transferred clearly less, and most of the gain came from the first four to eight people (\cref{fig:pooled}C). People also differed amongst themselves: with all three differences, one of the 16 people got almost none of their information from the pooled 64-channel decoder, and for the common 8-electrode layout the decoder's output flipped sign in one person.

These rankings follow from the assumed variability of each factor (cap rotation SD $3^\circ$, skull conductivity SD 0.2 in log units, code location SD 5~mm per axis) and from the shared anatomy. With individual cortical folding, which our simulated people lack, the location of the code would probably matter even more, because the topography of a code depends on the folding under it.

Cap placement also differs between sessions of the same person. A decoder from another placement lost little when the electrodes were displaced by a few millimeters, but about a quarter of the information (64 wet; less when pooled over many placements) at 10~mm (\cref{fig:pooled}B); the 8-electrode layouts were less sensitive. Together, for EEG, the main obstacle to decoders that transfer between people in our simulations is where the code lies on each person's cortex, not the cap or the skull.

% > ------ RESULTS ------ < %

% > ------ DISCUSSION ------ < %
\section{Discussion}
Decoding accuracy is used as evidence for representations in neuroscience, as the objective of BCI engineering, and as the premise of neural-data regulation; therefore, the theoretical upper limit of decoding is important to know for multiple scientific, practical, and legal reasons. Although the true upper limit is unknowable without a complete understanding of the neural code, our biophysical simulation provides a rigorous framework for exploring how decoding performance depends on various factors ranging from physics to recording method to data sampling.

\paragraph{Summary of results.} For a code that is easily decoded from neural spiking, the physics of the measurement dominated the budget: most of the information was lost between the cortex and the scalp electrodes, so that EEG needed many events to decode a persistent state that intracranial recordings decoded within a single event. Electrode placement mattered more than electrode count: a few well-placed electrodes captured most of the information of a dense net, whereas a layout not designed for the code captured a few percent. In this model, background brain activity limited intracranial recordings nearly as much as EEG. Lapses of the code hurt single-event decoding most for recordings that are otherwise nearly perfect, and so narrowed the gap between implants and the scalp for single events. Body signals unrelated to the code cost an ideal observer little, imperfect cleaning cost more, and code-related eye signals could supply most of the information of few-electrode EEG. A standard decoder needed hours of training data to approach its limit, so with limited data, fewer but better-placed electrodes decoded better than a 64-channel cap. Finally, decoders transferred poorly between people once the code moved by about a centimeter, for every recording method; for EEG, the location of the code mattered more than cap placement or skull conductivity, and pooling over a few people helped. Because the absolute values scale with the assumed strength of the code, the comparisons between setups are the more robust part of these results.

\paragraph{Implications for neuroscience.} A failure to decode should be compared with the ceiling before it is interpreted. For the code of \cref{fig:example}, LDA trained on 1000 events per class from a 64-channel cap recovered about a tenth of the information the recording contained; failing to decode with such amounts of data would be an algorithmic null result, not a biophysical one. Conversely, whether a code reaches the scalp depends on its depth, the folding of the cortex, and the cells that carry it, so a code that is invisible to EEG need not be absent from the brain. Relatedly, the ceiling might be higher --- and more easily reached --- for codes that manifest as changes in power or network synchronization rather than mean activity.

\paragraph{Implications for commercial neurotech.} For a code it was not designed for, an 8-channel dry headset had about a hundredth of the information of a 256-channel research system, and with realistic blinks and cognitive noise, a standard decoder trained on several hours of data reached about a tenth of even that ceiling. With few electrodes near the eyes, much of what such a device decodes can come from the eyes rather than the brain. Devices designed for a specific code can do far better: 8 dry electrodes placed over the code had about ten times the information of the common layout. In our simulations, the ideal observer knows when each event occurs, but this may be unknown or at least difficult to time exactly in real-world settings.

\paragraph{Implications for policy.} Within the class of codes modelled here, the ceiling bounds the concern of ``harvest now, decode later'': future algorithms can raise $\eta$ and $\agen$, but no algorithm can extract more information about such a code than the ceiling of the stored recording, and neither cleaning nor inferring unrecorded electrodes can add information to stored data. For consumer EEG, the gap between a standard decoder and the ceiling was up to about an order of magnitude in our simulations, so stored recordings may support more decoding than is possible today. Pooled decoders transferred most of a new person's information without any of their labelled data, so data pooled across people enable decoding of people who never provided labels; pooling also raises the decoder's efficiency, because it provides more training data. Rules premised on ``neural'' data should also consider that much of what is decoded from few-electrode EEG may come from the body, including states of interest to regulation, such as drowsiness, workload, or emotional state. 

\paragraph{Limitations.} Because these findings are based on biophysical simulations, the numerical results hold only if our assumptions and parameters are correct. We used values from the literature where possible, and swept parameters to show which trends are robust.

Five limitations stand out. First, the strength of the code's field was not calibrated against data: it comes from the example network of the transfer kernels, depends strongly on whether inhibitory cells carry the code, and omits the synaptic input that drives the code. Absolute information and recording times scale with it, whereas comparisons between field recordings do not; $\Ineur$, in addition, assumes independent neurons. Second, we modelled codes as changes in mean activity under Gaussian, stationary noise, observed by a decoder that knows when each event occurs. This covers transient, time-locked codes; sustained states, and codes carried by power, synchrony, or covariance, need other observers and may be more visible to EEG than rate codes. Third, the scalp background was compared with resting EEG, but the intracranial background was not, and the head model omits the CSF and uses a single skull conductivity value. Fourth, our decoders were a standard baseline that does not exploit the structure of the code. Fifth, all simulated people shared the \textit{fsaverage} anatomy and brain, and varied only in cap placement, skull conductivity, and the location of the code, so the generalization results depend on the assumed variability of these factors.

\paragraph{Additional explorations and future directions.} The simulations here illustrate what the framework \textit{can} do rather than survey every case, and the package is designed so that each assumption can be changed. Several extensions follow directly from the limitations above. The model of the code could be calibrated against measured dipole moments and evoked-potential amplitudes, and extended with inhibitory participation, the synaptic input that drives the code, information-limiting correlations between neurons, codes with more than two states, sustained states, and codes carried by power or covariance (with quadratic observers). The noise and head models could be extended with non-stationary noise, intracranial background validated against Utah-array and ECoG recordings, a CSF layer, and individual anatomy, which would also allow tests of generalization across people for implants. On the analysis side, the package already computes an attribution of the losses that does not depend on the order of the stages (Shapley shares), and natural next steps are measures of information that accumulate over events under cognitive noise, decoders that exploit the structure of the code, and the trade-off between pooling data across people, which raises a decoder's efficiency, and the resulting loss in generalization. The framework also distinguishes zero-shot generalization from decoders adapted to a new person's unlabelled data, for example by whitening a pooled decoder with that person's own noise covariance (the package computes both). We did not use adaptation here, to avoid excessive complexity, and because our simulated people share the template's brain, so their noise differs only through the forward model; real people also differ in alpha activity, muscle activity, electrode impedance, and more, which adaptation could partly compensate for. Adaptation matters for BCIs, which can be calibrated without labels, and for policy, because a person's noise statistics can always be estimated from their stored recordings. The most important extension is calibration against empirical decoding results, for example decoding movements from public EEG datasets, which would show how far current decoders are from the ceiling for real codes.

% > ------ DISCUSSION ------ < %

% > ------ METHODS: SIMULATION AND OBSERVERS ------ < %
\section{Methods}
\label{sec:methods}
All simulations and observers are implemented in the Python package \texttt{ephysbudget} (\href{https://github.com/mikexcohen/ephysbudget}{https://github.com/mikexcohen/ephysbudget}). Every model parameter carries a tag for the hypothesis it belongs to (\hyp{H1}--\hyp{H5}, plus CODE and numerical settings) and the budget factor it acts on, so that every result can be traced to the assumptions behind it. \Cref{tab:params} lists the default parameters. Names in \texttt{typewriter} font refer to functions or parameters of the package.

\begin{table}[!tbp]
  \centering
  \small
  \caption{Default parameters. Values not listed here are given in the text; all are parameters of the package (\texttt{describe(Params())}).}
  \label{tab:params}
  \begin{tabular}{@{}lp{0.48\textwidth}l@{}}
    \toprule
    Group & Parameter & Default \\
    \midrule
    Code & rate change of coding neurons, $\Delta r$ & 5~spikes/s \\
         & fraction of E / I cells that code, $p_E$ / $p_I$ & 0.1 / 0 \\
         & time course: Gaussian, centre / SD (FWHM) & 0.5~s / 80~ms (188~ms) \\
         & latency jitter of single neurons (SD) & 10~ms \\
         & events per second & 1 \\
         & patch taper width $\tau$ & 10~mm \\
    \midrule
    \hyp{H1} & kernel network: ball-and-stick E / I cells (LFPykernels example) & 8192 / 1024 cells, 150~\textmu m radius \\
         & membrane: passive, linearized at & $-65$~mV \\
         & baseline rates $r_E$ / $r_I$ & 2.3 / 4.9~spikes/s \\
         & densities $\rho_E$ / $\rho_I$ & $1.16 \times 10^5$ / $1.45 \times 10^4$~mm$^{-2}$ \\
         & conductivities brain / skull / scalp & 0.3 / 0.006 / 0.3~S/m \\
         & source space; minimum distance to inner skull & ico5 (2.5~mm); 5~mm \\
         & EEG master montage & GSN-HydroCel-256 \\
         & intracranial tissue conductivity; mean soma depth & 0.3~S/m; 1.1~mm \\
         & ECoG grid: contacts, pitch, diameter, height above pia & $16 \times 16$, 3~mm, 1~mm, 0.5~mm \\
         & Utah array: contacts, pitch, tip depth & 96, 0.4~mm, 1.5~mm \\
    \midrule
    \hyp{H2} & instrument noise, white / $1/f$ at 1~Hz (\textmu V/$\sqrt{\text{Hz}}$) & wet 0.05 / 0.5; dry 0.1 / 3; \\
         & & intracranial 0.05 / 0.1 \\
    \midrule
    \hyp{H3} & total brain noise (GSN-256, average reference, 1--40~Hz) & 15~\textmu V RMS \\
         & background correlation length $L$; exponent $\beta$; knee $f_{\mathrm{knee}}$ & 10~mm; 1; 1~Hz \\
         & body noise RMS: blinks, eye movements, frontalis, temporalis (each), neck & 20, 8, 3, 4, 3~\textmu V \\
    \midrule
    \hyp{H4} & decoder; features & shrinkage LDA; 10 window means \\
    \midrule
    \hyp{H5} & cap rotation (SD per axis); skull conductivity (SD, log); code location (SD per axis) & $3^\circ$; 0.2; 5~mm \\
         & simulated people & 12 (16 in \cref{fig:pooled}) \\
    \midrule
    Numerical & sampling rate; event window; analysis band & 1~kHz; 1~s; 0.5~Hz to Nyquist \\
         & white floor $\varepsilon$ on every sensor stage & $10^{-3}$~\textmu V/$\sqrt{\text{Hz}}$ \\
         & dense EEG array & GSN-256 + 6 + 1000 points \\
         & dense-array truncation (power relative to the floor) & $10^{-3}$ \\
         & margin of the source-stage observers & 30~mm \\
         & intracranial near zone; point sources beyond & 10~mm; 15~mm \\
         & depth-mode tolerance; CSD bins & $10^{-4}$; 100~\textmu m, $-500$ to $+1300$~\textmu m \\
    \bottomrule
  \end{tabular}
\end{table}

\subsection{Overview}
The simulation follows a code from the neurons that carry it to the electrodes, and computes at each stage how much an ideal observer can learn about the code:
\begin{enumerate}
  \item A \emph{code} specifies, for each alternative (state), which locations on the cortex participate and how strongly (\cref{sec:m-codes}).
  \item Participating neurons change their firing rates. Transfer kernels convert population spike rates into transmembrane currents: laminar current profiles and current dipoles (\cref{sec:m-currents}).
  \item Noise is added in layers: shot noise from the random timing of all spikes, background brain activity, instrument noise, and, for EEG, signals from the body (\cref{sec:m-currents,sec:m-background,sec:m-sensors}).
  \item Forward models carry the currents to EEG electrodes (boundary-element model) or to intracranial contacts (near-field model) (\cref{sec:m-sensors}).
  \item At each stage of \cref{fig:framework}, an ideal observer computes $\dsq$ per coding event, and each factor is the ratio of consecutive stages (\cref{sec:m-observer}).
  \item Beyond the ceilings, generalization across simulated people ($\agen$) and empirical decoders ($\eta$) are evaluated with the same noise model (\cref{sec:m-gen}).
\end{enumerate}

\paragraph{Time base.} Data are simulated as trials of $T = 1$~s sampled at $f_s = 1$~kHz, with one coding event per trial. All noise is stationary and periodic within the trial (circulant), so Fourier coefficients at different frequencies are independent and the observers below are exact in the frequency domain. Every stage, including $\Ineur$, uses the same analysis band, from 0.5~Hz to the Nyquist frequency. This drops the DC bin (the trial mean), which real recordings lose to electrode drift and high-pass filtering; using one band throughout makes the factors multiply exactly to the ceiling. Because trials are periodic, successive events are independent and their $\dsq$ adds. With $1/f$ background activity, neighbouring seconds of a real recording are somewhat correlated, so the information accumulated over long recordings is slightly overestimated.

\paragraph{Anatomy.} The cortex is the fsaverage template \citep{fischl2012}, with an ico5 source space (mean vertex spacing 2.5~mm; sources closer than 5~mm to the inner skull removed). Each vertex represents a column of cortex with its mesh area $A_v$ and outward normal $\mathbf{n}_v$. Codes are placed in a region of interest in left ventral sensorimotor cortex (precentral, postcentral, and pars opercularis labels below $z = 40$~mm), chosen for its relevance to speech decoding; nothing in the framework depends on this choice.

\subsection{Codes}\label{sec:m-codes}
We model rate codes. For alternative $a$, each vertex $v$ has a participation weight $w_a(v) \in [0, 1]$. A fraction $p_X w_a(v)$ of the neurons of population $X$ (excitatory E or inhibitory I) at that vertex raise their rate by $\Delta r$ with a common time course $s(t)$. The expected spike input from population $X$ at vertex $v$ is then
\begin{equation}\label{eq:rate}
  \lambda^{(a)}_{X,v}(t) = A_v \rho_X \left[ r_X + p_X\, w_a(v)\, \Delta r\, s_{\mathrm{pop}}(t) \right],
\end{equation}
with $\rho_X$ the number of neurons per mm$^2$ of cortex and $r_X$ the baseline rate. The code difference that the observers work with is the difference of \cref{eq:rate} between the two alternatives:
\begin{equation}\label{eq:codeD}
  \codeD_{X,v}(t) = A_v \rho_X\, p_X \left[ w_A(v) - w_B(v) \right] \Delta r\, s_{\mathrm{pop}}(t).
\end{equation}

\paragraph{Defaults.} The rate change is $\Delta r = 5$ spikes/s in 10\% of the excitatory cells ($p_E = 0.1$) and none of the inhibitory cells ($p_I = 0$), with a Gaussian time course $s(t)$ centred at 0.5~s (SD 80~ms; full width at half maximum 188~ms). Densities and baseline rates come from the kernel network (next section): $\rho_E \approx 1.16 \times 10^5$ and $\rho_I \approx 1.45 \times 10^4$ neurons/mm$^2$, and $r_E = 2.3$ and $r_I = 4.9$ spikes/s. Whether inhibitory cells carry the code is an assumption with large effects at the scalp, because their perisomatic synapses produce large dipoles (\cref{fig:physics}B); we use $p_I = 0$ unless stated otherwise.

\paragraph{Synchrony.} Each coding neuron has a fixed latency offset (Gaussian, SD $\sigma_j = 10$~ms). Single neurons keep the profile $s(t)$, but the population response is smeared: $S_{\mathrm{pop}}(f) = S(f)\, e^{-2\pi^2 f^2 \sigma_j^2}$. Jitter therefore does not change $\Ineur$ but lowers $\adip$.

\paragraph{Nested participation.} Within a vertex, the same neurons participate whenever both alternatives include it: a neuron with a uniformly distributed rank $u$ participates in alternative $a$ if $u < p_X w_a(v)$. Only the neurons that participate in one alternative but not the other carry information, which is why only $|w_A - w_B|$ enters $\Ineur$ (\cref{eq:ineur}).

\paragraph{Patches.} The codes in this paper are patches: $w = 1$ within geodesic distance $r - \tau/2$ of a centre vertex, falling to 0 at $r + \tau/2$ with a cosine ramp ($\tau = 10$~mm). The smooth border makes the results nearly independent of the mesh resolution (sharp edges add spurious information at the dipole stage; \cref{tab:convergence}). We call $r$ the radius of the patch ($w = 1/2$) and the region with $w = 1$ its core (radius $r - 5$~mm). Patches with $r \le 5$~mm have no core: their weight stays below 1 everywhere and their tapered edge extends to $r + 5$~mm. To place a code elsewhere (\cref{fig:generalization,fig:pooled}), each centre moves to the source vertex nearest its displaced position within a geodesic distance of 1.5 times the displacement (plus one vertex spacing), so that it does not jump to the opposite wall of a sulcus, and the pair keeps its geodesic separation (\texttt{Code.relocated}).

\paragraph{Cognitive noise.} In \cref{fig:unrelated}E and \cref{fig:decoders}, the code varies from event to event: on each event the population response is $b\,a\,s_{\mathrm{pop}}(t - \tau)$, with amplitude $a \sim \mathcal{N}(1, (0.5\kappa)^2)$, latency $\tau \sim \mathcal{N}(0, (50\kappa~\mathrm{ms})^2)$ shared by all coding neurons, and $b = 0$ (a lapse) with probability $0.25\kappa$, otherwise 1. A single severity $\kappa$ scales all three.

\paragraph{Formats.} Pairs (two alternatives) are used throughout this paper. The package also handles multiclass codes (reduced to $K = n_{\mathrm{alt}} - 1$ contrasts) and $K$-dimensional latent codes, for which every stage returns a $K \times K$ Fisher matrix instead of a scalar $\dsq$. Codes carried by changes in power or synchrony of ongoing activity, rather than in mean activity, require a quadratic observer and are not modelled.

\subsection{From spikes to currents}\label{sec:m-currents}
\paragraph{Transfer kernels.} We use the kernel method of \citet{hagen2022} (LFPykernels), applied to its example network of excitatory and inhibitory ball-and-stick neurons with passive membranes linearized around $-65$~mV, including the conductance load of the synapses on the membrane time constant. For each presynaptic population $X$, the kernel $H_X$ is the response of all postsynaptic cells to one spike of one neuron in $X$ (synaptic and return currents), averaged over synapse placements and delays. Two probes of the same kernels are kept: the laminar current source density across depth (100~\textmu m bins from $-500$ to $+1300$~\textmu m relative to the mean soma depth), and the current dipole moment along the cortical normal. The currents at vertex $v$ are linear in the spike input, $\sum_X H_X * \lambda_{X,v}$. A single, simple network is a strong simplification; a layered network with more populations \citep{hagen2022} would change the dipole kernels, and in particular the relative contribution of inhibitory cells.

\paragraph{Shot noise.} The spikes of all neurons, coding or not, are Poisson at their baseline rates. By Campbell's theorem, the resulting current fluctuations at vertex $v$ have cross-spectral density across depth
\begin{equation}\label{eq:shot}
  \mathbf{S}_v(f) = A_v \sum_X \rho_X\, r_X\, \mathbf{H}_X(f)\, \mathbf{H}_X(f)^{\mathsf{H}},
\end{equation}
independent across vertices. Shot noise is the intrinsic noise of the neural stage and is never switched off: it carries the spiking variability that keeps $\Ineur$ finite. At the source stages it is included for the vertices near the code; at the sensor stages, for the whole cortex.

\paragraph{The dipole stage.} With $n_{\mathrm{pop}}$ populations, every current profile at a vertex lies in the span of the $n_{\mathrm{pop}}$ kernel profiles at each frequency. As long as these profiles are linearly independent (they are for the default kernels), observing the laminar currents is equivalent to observing the population spike counts per vertex. The observer of the dipole stage therefore works in population-input coordinates, and the kernels first affect information at the projection stage. This is why cell morphology and synapse placement do not enter $\adip$ (\cref{sec:framework}). The observers of the dipole and background stages see the region of interest plus a 30~mm margin, beyond which correlations with the code region are below $e^{-3}$ of their peak. Strictly, the data-processing inequality between the background and projection stages therefore holds only up to this truncation, because distant sources carry a little information about the local background; the effect is negligible.

\subsection{Background activity}\label{sec:m-background}
Background activity is a relative modulation $q_v(t)$ of the baseline rates, shared by the populations at a vertex: population $X$ at $v$ emits $A_v \rho_X r_X\, (1 + q_v(t))$ spikes per second on average. It therefore has the laminar profile of baseline network activity (rank one across populations). Its statistics are separable in space and frequency:
\begin{equation}\label{eq:bg}
  \mathrm{Cov}\big(q_u, q_v\big)(f) \propto \frac{e^{-d_{uv}/L}}{(f + f_{\mathrm{knee}})^{\beta}},
\end{equation}
with $d_{uv}$ the Euclidean distance within a hemisphere ($L = 10$~mm; no correlation across hemispheres), $\beta = 1$, and $f_{\mathrm{knee}} = 1$~Hz. The scalp spectrum is additionally shaped by the kernels' dipole transfer function. Because one modulation drives both populations, the background has a single laminar profile, which differs from that of an excitatory-only code; separate modulation of excitatory and inhibitory cells, or afferent input with its own profile, would be alternatives.

\paragraph{Calibration.} The amplitude is set once per model, so that the total brain noise (background plus whole-cortex shot noise) has an RMS of 15~\textmu V between 1 and 40~Hz on the full 256-channel EEG montage (average reference). This requires a relative rate modulation of about 1\%; shot noise alone gives about 2.8~\textmu V. Calibrating the total, rather than the background alone, means that changes to the shot-noise model cannot silently change the EEG amplitude. The calibration never depends on the array under study, so the same brain is recorded by all modalities. The amplitude matches resting EEG (median channel RMS 16~\textmu V, 64 channels, 30 people; \cref{fig:unrelated}A--B); $\beta$, $f_{\mathrm{knee}}$, and $L$ were not fitted to data (their effect is shown in \cref{fig:unrelated}D), and the background has no alpha rhythm.

\subsection{Sensors}\label{sec:m-sensors}
\paragraph{EEG.} Three-shell boundary-element model of the fsaverage head (MNE-Python, \citealp{gramfort2013}; BEM ico4; conductivities 0.3, 0.006, and 0.3~S/m for brain, skull, and scalp), with dipoles at the source-space vertices oriented along the cortical normal. The GSN-HydroCel-256 net is the master montage, and every EEG array is a subset of it; standard research and consumer layouts are mapped to the nearest GSN-256 electrodes. Layouts named after consumer devices stand for a type of device (few electrodes, placed for general use) rather than the exact product; electrode counts include the reference, so the common 8-electrode layout (the default positions of the OpenBCI Cyton) has seven reference-free channels. Data are represented in reference-free coordinates (the $n - 1$ dimensional space orthogonal to a common offset), which is equivalent to any single-electrode or average reference; noise common to all electrodes, such as noise at the reference electrode, therefore carries no cost.

\paragraph{ECoG and LFP.} MNE models dipoles only, and intracranial contacts are close enough to the sources that the full laminar profile matters, so intracranial contacts have their own near-field model:
\begin{itemize}
  \item \textit{Currents.} Each vertex is a column carrying the kernels' laminar current profile per spike; the mean soma depth is 1.1~mm below the pia (pia = white surface plus cortical thickness along the normal). The profiles of all populations and frequencies span seven depth modes (to a relative tolerance of $10^{-4}$). These modes are not in phase, so intracranial noise has complex cross-spectra, which all observers handle.
  \item \textit{Volume conductor.} Homogeneous tissue ($\sigma = 0.3$~S/m): a point current $I$ at distance $r$ gives potential $I / (4\pi\sigma r)$. The insulating backing of an ECoG grid doubles the potentials (method of images). Skull, scalp, CSF, and dura are not modelled for intracranial contacts.
  \item \textit{Lateral structure.} One spike's postsynaptic currents spread over a disc of 150~\textmu m radius, and a vertex's neurons spread over the vertex's share of the cortical surface. Within 10~mm of a contact this spread is integrated numerically on the mesh triangles; farther away, a 7-point rule per vertex is used, and beyond 15~mm point sources (convergence in \cref{tab:convergence}). Shot noise at the contacts is integrated in the same way, which resolves neurons below the scale of a vertex near the contacts; this dominates the shot noise of LFP.
  \item \textit{Layouts.} ECoG grid of $16 \times 16$ contacts (3~mm pitch, 1~mm diameter) draped 0.5~mm above the highest pial point within 3~mm of each contact (one pitch: the sheet is taut between contacts), so that it bridges sulci narrower than about 6~mm rather than following them down. Utah arrays of 96 contacts ($10 \times 10$ minus corners, 0.4~mm pitch) with tips 1.5~mm below the pia. Grids and arrays are placed on exposed cortex (within 2~mm of the hemisphere's convex envelope). The reference is distant and ideal.
\end{itemize}
EEG dipoles sit at the white surface, whereas the intracranial columns are centred about 2~mm closer to the pia, a small inconsistency for comparisons across modalities.

\paragraph{Dense virtual arrays.} $\aproj$ compares an idealized, densely sampled field with the information at the background stage; $\achan$ compares the actual array with that dense field. Each dense array is a superset of the actual arrays it is compared with, so $\achan \le 1$ by construction. EEG: all GSN-256 positions, the six reference electrodes used for body signals, and 1000 points on the scalp surface. ECoG: the grid contacts plus a 1~mm lattice extending 5~mm beyond. LFP: the contacts plus a 0.2~mm lattice around each array at three depths. A noise-free dense field is ill-posed (its covariance becomes singular), so every sensor stage carries a white floor of $\varepsilon = 10^{-3}$~\textmu V/$\sqrt{\text{Hz}}$, and dense arrays are reduced to the directions where brain signals have more than $10^{-3}$ of that floor's power. $\aproj$ and $\achan$ individually depend on $\varepsilon$ and on the density of the dense array (a denser array or a lower floor can only raise the dense-field $\dsq$), whereas their product, the physically meaningful quantity, hardly does (\cref{tab:convergence}). The dense EEG field had not fully converged in density, so $\aproj$ is slightly underestimated and $\achan$ slightly overestimated.

\paragraph{Instrument noise.} Independent across channels, with a one-sided power spectral density per electrode of $\sigma_{\mathrm{w}}^2 + \sigma_{\mathrm{p}}^2 \cdot (1~\mathrm{Hz}/f)$: white amplifier noise plus $1/f$ electrode noise. Presets ($\sigma_{\mathrm{w}}$ / $\sigma_{\mathrm{p}}$ in \textmu V/$\sqrt{\text{Hz}}$): wet EEG 0.05 / 0.5; dry EEG 0.1 / 3; intracranial 0.05 / 0.1. Noise levels are physical densities, so results do not depend on the sampling rate. The presets are round numbers rather than measurements of particular devices (\hyp{H2}).

\paragraph{Body signals (EEG).} Six components are added directly at the electrodes, each a scalp topography times a time course: blinks, horizontal eye movements, and the frontalis, left and right temporalis, and neck muscles. The topographies are parametric: each decays exponentially with distance (length constant 30 to 45~mm) from an anchor point defined relative to the nasion, the preauricular points, or the head centre; horizontal eye movements are the difference of two anchors near the outer canthi. Eye signals have a low-pass spectrum ($1/(1 + (f/2~\mathrm{Hz})^2)$), and muscle signals a band from about 20 to 150~Hz. The RMS of the code-unrelated activity at the electrode where each is largest is 20~\textmu V (blinks), 8~\textmu V (eye movements), 3~\textmu V (frontalis and neck), and 4~\textmu V (each temporalis). Code-unrelated body activity is Gaussian noise, except for the sparse blinks of \cref{fig:decoders}; a code-related body signal is a mean difference added at the scalp with the code's time course. Cleaning is a projection that removes a chosen set of body topographies before storage ($\aclean$). These topographies are placeholders; templates measured from data (for example, from independent component analysis of recordings with EOG and EMG) would be more realistic.

\subsection{The ideal observer}\label{sec:m-observer}
At every stage, the data are linear in the code plus Gaussian noise that is stationary within the trial. The Fourier coefficients at different frequencies are then independent, and \cref{eq:hotelling} is evaluated per frequency bin and summed:
\begin{equation}\label{eq:fisher}
  \dsq = \sum_{k \in \text{band}} c_k\, \mathrm{Re}\!\left( \bm{\delta}_k^{\mathsf{H}}\, \mathbf{P}_k^{-1}\, \bm{\delta}_k \right),
\end{equation}
where $\bm{\delta}_k$ is the Fourier coefficient of the mean difference at the stage's observations at frequency $f_k$ (at the sensors, $\mathbf{G}\codeD_k$), $\mathbf{P}_k$ is the noise cross-spectral matrix at that frequency (at the sensors, the sum of all noise components, each a spatial covariance times its own spectrum), and $c_k$ counts positive and negative frequencies. \Cref{eq:fisher} is exact for the simulated data. The stages differ only in what the observer sees and which noise is present (\cref{tab:stages}).

\begin{table}[!tbp]
  \centering
  \small
  \caption{What the ideal observer sees at each stage. Each stage adds to the noise of the one above it.}
  \label{tab:stages}
  \begin{tabular}{@{}lll@{}}
    \toprule
    Stage & Observer sees & Noise \\
    \midrule
    $\Ineur$ & spike trains of all coding neurons & Poisson spiking \\
    dip & population spike input near the code (equivalently, & shot noise of all local neurons \\
        & laminar currents) & \\
    bg & same & + background activity \\
    proj & dense virtual array & same, from the whole cortex \\
    chan & actual array & same \\
    noise & actual array & + instrument noise \\
    body & actual array, raw (EEG) & + body signals and noise \\
    ceil & actual array after cleaning (EEG) & same, projected \\
    \bottomrule
  \end{tabular}
\end{table}

\paragraph{Neural information.} Spike counts are Poisson. We use the Gaussian approximation with the baseline variance, which is the same approximation that underlies the Campbell shot noise (\cref{eq:shot}), so that the data-processing inequality holds exactly between $\Ineur$ and the dipole stage. Each coding neuron of population $X$ then contributes $\Delta r^2 E_s / r_X$, where $E_s = \sum_k c_k |S_k|^2$ is the energy of the single-neuron profile $s(t)$ in the analysis band (approximately $\int s(t)^2\, dt$). With nested participation, the number of neurons that differ between the alternatives is $A_v \rho_X p_X |w_A(v) - w_B(v)|$, so
\begin{equation}\label{eq:ineur}
  \Ineur = \Delta r^2 E_s \sum_X \frac{\rho_X\, p_X}{r_X} \sum_v A_v \left| w_A(v) - w_B(v) \right|.
\end{equation}
$\Ineur$ is proportional to the number of coding neurons that differ between the states. The Gaussian approximation overstates $\Ineur$ when the rate change is large relative to the baseline, because the Poisson variance grows with the rate: for the default code (up to 5~sps on a baseline of 2.3~sps), the mean variance of the two states instead of the baseline variance would give about half the value. At the dipole stage, the observer sees the pooled count of all neurons at each vertex, and the same calculation gives, for one coding population, $\adip \approx p_X\, \big(\sum_v A_v (w_A - w_B)^2 / \sum_v A_v |w_A - w_B|\big)\, (E_{s,\mathrm{pop}} / E_s)$, where the last term is the effect of latency jitter. The loss from pooling is thus essentially the fraction of coding neurons, and every ratio between a field recording and $\Ineur$ scales with it.

\paragraph{Source and sensor stages.} At the dipole and background stages the observer works in population-input coordinates, where shot noise is diagonal and the background is rank one across populations; the inverse in \cref{eq:fisher} then follows from the Woodbury identity at a cost linear in the number of vertices. At the sensor stages, the noise components do not share spatial eigenvectors, so each frequency bin requires one $d \times d$ solve ($d \le 256$ for actual arrays; the reduced dimension for dense arrays).

\paragraph{Factors and attribution.} Each factor is the ratio of $\dsq$ at a stage to $\dsq$ at the stage before, with all earlier stages in place (e.g., $\abg = \dsq_{\mathrm{bg}} / \dsq_{\mathrm{dip}}$). Every factor except $\abody$ is $\le 1$ by the data-processing inequality (up to the truncation of the source stages). Sequential ratios depend on the order of the stages (for example, $\aproj$ depends on how strong the background is). For an order-free attribution of the total loss, the package can switch subsets of factors to their ideal values (no background, no instrument noise, dense array, and so on) and compute Shapley shares \citep{shapley1953} of $-\log(\Ceil / \text{reference})$.

\paragraph{Non-Gaussian data.} With cognitive noise, the data are a mixture over amplitude, latency, and lapses, and \cref{eq:fisher} no longer gives the ideal observer. The projections of the whitened data onto the whitened templates of the two states at each frequency remain sufficient statistics, so the ideal observer's likelihood ratio is computed from them by marginalizing over the amplitude (analytically), the latency (on a grid), and lapses. Its accuracy is estimated by Monte Carlo over simulated events, and lapses enter exactly (a lapse is decided correctly with probability 1/2). We report the accuracy-equivalent $\dsq = (2\Phi^{-1}(\mathrm{accuracy}))^2$, the $\dsq$ that gives the same accuracy for Gaussian data; for Gaussian data it equals \cref{eq:fisher}. A fraction $p$ of lapses caps the accuracy at $1 - p/2$ and hence $\dsq$ at $(2\Phi^{-1}(1 - p/2))^2$ (\texttt{decode/cognitive.py}). The accuracy-equivalent $\dsq$ is a single-event measure: unlike \cref{eq:fisher}, it does not add over events or multiply across stages.

\paragraph{From $\dsq$ to accuracy and time.}
\begin{itemize}
  \item Accuracy of the Bayes-optimal observer on one event: $P_c = \Phi(\dprime/2)$. Thus $\dprime = 2$ is 84\% correct.
  \item Over independent events of a persistent state, $\dsq$ adds. The recording time needed to reach a target is $T^{*} = \dsq_{\mathrm{target}} / (\dsq \text{ per second})$.
\end{itemize}

\subsection{Time to reach $\dprime = 2$}\label{sec:m-time}
\Cref{fig:example}E plots the time needed to reach $\dprime = 2$. There are two regimes.
\begin{itemize}
  \item \textbf{Several events} ($\dsq$ per event $< 4$; EEG): $T^{*} = 4 / \dsq$ seconds at one event per second.
  \item \textbf{Within one event} ($\dsq$ per event $\ge 4$; spikes, LFP, ECoG): the shortest data window, within one event, in which the ideal observer reaches $\dprime = 2$. Here $4/\dsq$ would be misleading, because the information is not spread evenly over the event.
\end{itemize}

\paragraph{Windowed observer (LFP, ECoG).} Data are binned into 5~ms bins (sums of samples). The time-domain noise covariance follows from the spectra: $\mathbf{R}(\tau) = \sum_c \mathcal{F}^{-1}[\mathrm{psd}_c](\tau)\, \mathbf{C}_c$ for noise components $c$ with spatial covariance $\mathbf{C}_c$. For a window of $n$ bins starting at bin $t_0$, the observer sees the stacked vector of binned channel data, with mean difference $\bm{\mu}_{t_0,n}$ and block-Toeplitz covariance $\bm{\Sigma}_n$, and
\begin{equation}\label{eq:window}
  \dsq(t_0, n) = \bm{\mu}_{t_0,n}^\top\, \mathbf{Q}^\top \left( \mathbf{Q} \bm{\Sigma}_n \mathbf{Q}^\top \right)^{+} \mathbf{Q}\, \bm{\mu}_{t_0,n},
\end{equation}
where $\mathbf{Q}$ removes the mean of each channel within the window. Treating the window mean as unknown is the windowed counterpart of dropping DC from the analysis band (for short windows near the peak of the response it also removes part of the signal, so the times within one event are conservative); with the full trial as the window, \cref{eq:window} reproduces \cref{eq:fisher} exactly. Because the noise is stationary, one Cholesky factorization of the longest window (300~ms) gives every shorter window and every start time. The reported time is the shortest $n$ (interpolated) for which the best start time reaches $\dsq = 4$.

\paragraph{Recorded spikes.} Nobody records millions of neurons, so the spike setup in the figures is an optimistic recording rather than $\Ineur$:
\begin{itemize}
  \item 1000 multi-unit sites, 500 per patch, placed at the contacts of the two 96-contact Utah arrays (about five sites per contact).
  \item Each unit pools 5 neurons of the vertex nearest its contact, drawn from the local population (E or I in proportion to density). Each neuron codes as in \cref{sec:m-codes} (nested between the alternatives, at the participation weight of that vertex).
  \item Spiking is Poisson at baseline plus the code, with no background modulation and no spike-sorting errors.
  \item $\dsq$ per event is the band Fisher information of the units (the same convention as $\Ineur$). The time to $\dprime = 2$ comes from the exact ideal observer: the Poisson likelihood-ratio test on spike counts in 0.5~ms bins, in a window centred on the response peak, with accuracy estimated by Monte Carlo (40{,}000 events per alternative); the reported time is where accuracy reaches 84\%. The Gaussian approximation gives a similar time (3.0 vs.\ 4.0~ms).
\end{itemize}
These choices favour the spikes: all units sit inside the code patches, and their rates are not modulated by background activity. Moreover, the spike, LFP, and ECoG observers all know when the event starts, whereas a real decoder must also find it, so the times within one event are optimistic.

\subsection{Generalization and decoders}\label{sec:m-gen}

\paragraph{Simulated people.} People are perturbations of the template (\texttt{sim/subjects.py}), drawn independently per person:
\begin{itemize}
  \item \textit{Cap placement:} the GSN-256 net (and with it every layout mapped onto it) is rotated about the origin of the head frame, with a rotation angle about each head axis drawn from $\mathcal{N}(0, \sigma_{\mathrm{cap}}^2)$ (default $\sigma_{\mathrm{cap}} = 3^\circ$, a median displacement of about 6~mm per electrode). The electrodes keep their labels, so a decoder applied to a new person reads the same electrodes at slightly different positions.
  \item \textit{Skull conductivity:} log-normal around the template value (SD 0.2 in log units), with a new boundary-element solution and forward model for each person.
  \item \textit{Location of the code:} a 3D displacement with SD 5~mm per axis, applied along the cortex as in \cref{sec:m-codes}.
\end{itemize}
The brain itself (kernels and background amplitude) is that of the template, so a person with a more conductive skull has larger EEG. Head size and shape and individual cortical folding are not varied; they would require individual MRIs. Twelve people by default; 16 in \cref{fig:pooled}.

\paragraph{Generalization.} For a fixed linear decoder $\mathbf{w}$ applied to person $s$ with code difference at the sensors $\bm{\mu}_s = \mathbf{G}_s \codeD_s$ and noise covariance $\bm{\Sigma}_s$ at the sensors, $\dprime_s(\mathbf{w}) = \mathbf{w}^\top \bm{\mu}_s / \sqrt{\mathbf{w}^\top \bm{\Sigma}_s \mathbf{w}}$. Then
\begin{equation}\label{eq:agen}
  \agen(\mathbf{w}) = \frac{\mathbb{E}_s\left[\dprime_s |\dprime_s|\right]}{\mathbb{E}_s\left[\bm{\mu}_s^\top \bm{\Sigma}_s^{-1} \bm{\mu}_s\right]} \le 1,
\end{equation}
where the signed square penalizes a decoder whose output flips polarity in some people. A decoder calibrated on each person has $\agen = 1$. The transferred decoder is pooled LDA trained on unlimited data from other people, $\mathbf{w} = \bm{\Sigma}_{\mathrm{pool}}^{-1} \bar{\bm{\mu}}$, where $\bar{\bm{\mu}}$ is the mean code difference and $\bm{\Sigma}_{\mathrm{pool}}$ is the pooled within-class covariance: the mean noise covariance of the training people plus the spread of their class means. Each person is decoded by a decoder trained on all others, or on random subsets of $n$ of them; for $n = 1$ the decoder is that of one other person, $\mathbf{w} = \bm{\Sigma}_j^{-1} \bm{\mu}_j$. This decoder uses no data from the new person. $\agen$ is computed exactly in the real Fourier representation of the data: the mean noise covariance is block-diagonal over frequency, and the spread of the class means is a low-rank term handled with the Woodbury identity (\texttt{observers.alpha\_gen}). When only the location of the code differs (\cref{fig:generalization}), transfer can be computed for any modality, including recorded spikes and LFP, from the Gram matrices of the original and the moved code (\cref{fig:generalization} specifics).

\paragraph{Decoder efficiency.} Empirical decoders (LDA with the Ledoit--Wolf shrinkage estimate of the covariance; \citealp{ledoit2004}) are trained on features of window means per channel (10 windows of 100~ms per event), with learning curves from 10 to $10^5$ training events per class. The features are linear in the data, so they are drawn directly: their Gaussian part (brain, instrument, and Gaussian body noise) has mean and covariance given by the model's spectra, and the non-Gaussian parts (cognitive noise, sparse blinks) are added event by event. A trained decoder $(\mathbf{w}, b)$ is scored without held-out data: given the non-Gaussian parts of an event, its score is normal with variance $\mathbf{w}^\top \bm{\Sigma} \mathbf{w}$, so the accuracy is the average of $\Phi$ over $5 \times 10^4$ draws of the non-Gaussian parts per class, reported as the accuracy-equivalent $\dsq$ (negative below chance). The same rule with the exact class means and pooled covariance of the features gives the decoder's limit for unlimited data, so $\etaclass$ is that limit relative to the ideal observer, and $\etadata$ is the empirical $\dsq$ relative to the limit. For Gaussian data the limit equals the ideal observer restricted to the features, and the learning curve can be checked against small-sample theory for linear classifiers \citep{raudys1980} (\texttt{decode/decoders.py}).

\subsection{Validation}
The package has an automated test suite, which runs on a three-shell sphere head for speed (a few tests use fsaverage, as do all figures). The tests check:
\begin{itemize}
  \item \textit{Analytic against simulated data.} A trial sampler generates every noise component with the same circulant statistics as the observers; the covariance and means of sampled trials match the model, an observer fitted to sampled data converges to \cref{eq:fisher}, shot noise matches kernel-filtered Poisson spike trains, and continuous recordings match sampled trials.
  \item \textit{Data-processing inequality.} Every factor except $\abody$ is $\le 1$, $\achan$ equals the exact selection from the dense array, $\adip$ matches its analytic value, recorded spikes carry less information than $\Ineur$, and identical alternatives give zero.
  \item \textit{Numerical engines.} The source and sensor observers, including the complex cross-spectra of intracranial noise, match brute-force calculations; the windowed observer matches the frequency-domain observer for the full window and a brute-force time-domain calculation for short windows; intracranial currents are conserved and the near-field potentials match analytic solutions.
  \item \textit{Calibration and attribution.} The total brain noise has the calibrated RMS; Shapley shares sum to the total loss; dense arrays converge in the truncation of their basis.
  \item \textit{Cognitive noise, decoders, and generalization.} Without cognitive noise, the Monte Carlo ideal observer matches $\Phi(\dprime/2)$ and lapses cap the accuracy at $1 - p/2$; the sampled features of the decoder simulation match their exact moments and the semi-analytic accuracy matches empirical accuracy; LDA with ample data reaches the feature-restricted ideal observer; $\agen \le 1$, $\agen = 1$ for identical people, and one-to-one transfer matches its direct calculation.
\end{itemize}
Convergence in the numerical settings was checked for the code of \cref{fig:example} (\cref{tab:convergence}).

\begin{table}[!tbp]
  \centering
  \small
  \caption{Numerical convergence for the code of \cref{fig:example}: $\dsq$ per event at the dense scalp field (proj), at the 256-electrode array without instrument noise (chan), and with wet instrument noise for 64 and 256 electrodes. Default settings in bold.}
  \label{tab:convergence}
  \begin{tabular}{@{}llcccc@{}}
    \toprule
    Setting & Value & proj & chan, 256 & 64 wet & 256 wet \\
    \midrule
    white floor $\varepsilon$ (\textmu V/$\sqrt{\text{Hz}}$) & $10^{-2}$ & 6.51 & 4.55 & 0.239 & 0.753 \\
     & $\mathbf{10^{-3}}$ & 8.10 & 5.00 & 0.239 & 0.753 \\
     & $10^{-4}$ & 8.61 & 5.07 & 0.239 & 0.753 \\
    dense scalp points & 500 & 7.95 & & & \\
     & \textbf{1000} & 8.10 & & & \\
     & 2000 & 8.27 & & & \\
    dense truncation & $10^{-2}$ & 8.06 & & & \\
     & $\mathbf{10^{-3}}$ & 8.10 & & & \\
     & $10^{-4}$ & 8.10 & & & \\
    source space (vertex spacing) & ico4 (5.0~mm) & & & 0.238 & 0.761 \\
     & \textbf{ico5 (2.5~mm)} & & & 0.239 & 0.753 \\
    \bottomrule
  \end{tabular}
\end{table}

The dense field rose by about 2\% per doubling of the scalp points, whereas the actual arrays did not depend on the dense array at all, and with instrument noise they did not depend on $\varepsilon$. On the coarser ico4 source space (with the patch centres moved to the nearest ico4 vertices, about 2~mm away), $\Ineur$ and the source stages changed by about 11\%, because the discretized patches cover a different area, but $\adip$ and the EEG information changed by about 1\%. For the intracranial contacts, changing the near-zone radius from 10 to 14~mm, or halving the quadrature spacing, changed $\dsq$ by less than 0.3\%.

\subsection{\Cref{fig:example} specifics}
\begin{itemize}
  \item Two patches ($r = 10$~mm, 20~mm apart along the cortex), with both centres on exposed cortex (within 2~mm of the hemisphere's convex envelope), so that an ECoG grid and Utah arrays can reach them. One Utah array at each centre; the ECoG grid centred between them.
  \item EEG with wet electrodes and no body signals; intracranial noise preset for ECoG and LFP.
  \item Panels B--D: 2000 sampled trials per state, 64-channel montage, low-pass filtered at 20~Hz for display only.
  \item Panel F: montages of common consumer and research systems (8 to 256 channels), mapped onto GSN-256. $\agen = 0.5$ is assumed for illustration.
  \item Panel G: median over 12 placements of the patch pair per separation.
  \item Script: \texttt{papers/decbudget/figure2.py} (about 3~minutes with cached forward models).
\end{itemize}

\subsection{\Cref{fig:physics} specifics}
\begin{itemize}
  \item Script: \texttt{papers/decbudget/figure3.py}; each panel group is cached separately (about 3~h for the first run with 8 parallel jobs on a 6-core CPU, plus 39~h for ZUNA in panels J--K; seconds to re-render).
  \item Panel A: for each separation, six placements of the patch pair ($r = 10$~mm) with both centres on exposed cortex; a new ECoG grid and two Utah arrays for each placement.
  \item Panel B: the \cref{fig:example} pair; E, I, or both populations with participating fractions from 1 to 100\%.
  \item Panel C: one patch vs.\ no activity at the \cref{fig:example} centre \textit{A}. Fixed count: $p_E$ scaled so that the number of coding cells equals that of a 10~mm patch with $p_E = 0.1$ (3.1 million). Fixed fraction: $p_E = 0.1$.
  \item Panels D--E: pairs of vertices on the precentral and postcentral walls of the central sulcus (depth $> 8$~mm below the envelope, 4--10~mm apart in space, normals anti-parallel (dot product $< -0.8$), facing each other, $> 20$~mm apart along the cortex); six pairs spread over the sulcus by farthest-point selection. Patches $r = 5$~mm. Codes: \textit{A} vs.\ \textit{B}; \textit{A}+\textit{B} vs.\ rest; each wall vs.\ rest. Utah arrays on the nearest gyral crown of the same gyrus (within 1~mm of the envelope and locally flat: the envelope normal within 3~mm tilted by less than $20^\circ$ from that within 15~mm), inserted perpendicular to it; ``spikes in the walls'' places the 1000 units in the patches themselves.
  \item Cancellation index: $\dsq_{A+B} / (\dprime_A + \dprime_B)^2$, where $\dprime_A$ and $\dprime_B$ are for each wall alone vs.\ rest. Two fields that add coherently give 1; two equally informative signals recorded by separate electrodes (independent noise) give 0.5.
  \item Panel F: a patch ($r = 5$~mm) centred at each of the 707 vertices of the region of interest (ventral pre- and postcentral gyri and pars opercularis), each vs.\ rest. Depth: area-weighted mean depth below the hemisphere's convex envelope. Alignment: $|\sum_v A_v w_v \vect{n}_v| / \sum_v A_v w_v$. Regression: ordinary least squares of $\ln \dsq$ on depth and alignment (additive model; $R^2 = 0.95$; $-0.134$ per mm of depth, i.e., 13\% of the information per mm).
  \item Panels G--I: exact $\dsq$ for any subset of the GSN-256 electrodes (each subset with its own average reference) from the 256-channel problem. Optimal: the best pair, then greedy addition up to 64. Nearest: electrodes ordered by distance from the peak of the code topography. Evenly spread: farthest-point sampling. Rows: GSN electrodes within 12~mm of the plane through AFz or Pz and both preauricular points, 16 spread from left to right.
  \item Panels J--K: the \cref{fig:example} pair with $p_E = 0.3$ (so that decoders reach reliable values with a few thousand events). Continuous simulated recordings at 256~Hz, 60~s each, one event per second in balanced random order, with Gaussian noise generated over the whole recording (the model's spectra and covariances, no seams between events); 1200 events per state. Measured montages: OpenBCI 16 and 10-10 (64), mapped onto GSN-256.
  \item ZUNA1.1 (\texttt{zuna} 1.1.6, CPU) sees only the measured channels and infers the other GSN-256 channels at their positions (head frame); it never sees their data, so they do not leak through its average reference or normalization. Settings: 0.5~Hz high-pass, 1~s segments (one event each), 2 diffusion steps instead of the default 50 (as accurate in a test, four times faster, and closer to the model's mean prediction). Three adaptations, without changing the model: attention computed with PyTorch's standard attention and an explicit mask (ZUNA's own route on Apple GPUs); the positions of the inferred channels given in the head frame, like those of the measured channels (ZUNA takes them from the montage's own frame, about 2~cm away for GSN-256); and the inferred channels rescaled to the measured channels' amplitude (ZUNA scales added channels by the amplitude of the reference signal). About 29~s per 1-s segment on the 6-core CPU (39~h for the 4800 segments). Code: \texttt{ephysbudget/decode/superres.py}.
  \item Decoder: shrinkage LDA on window means (0.35--0.65~s), half of the events for training and half for testing, the same events for all inputs; $\dsq = 2\,[\Phi^{-1}(\mathrm{AUC})]^2$.
  \item Panel L: as \cref{fig:example}; the dense intracranial fields (about 12,000 virtual contacts for LFP) exceeded memory and were skipped.
\end{itemize}

\subsection{\Cref{fig:extent} specifics}
\begin{itemize}
  \item Script: \texttt{papers/decbudget/figure4.py} (about 10~min).
  \item One patch vs.\ no activity at the \cref{fig:example} centre \textit{A}; one Utah array centred there (LFP; spikes from 1000 multi-unit sites of five neurons each). Radii 2--30~mm (17 values), fractions of E cells 1--100\% (17 values, log-spaced); every cell computed directly (field information scales with the square of the fraction, spike information does not).
  \item Fixed count: $p_E(r) = 0.1 \sum_v A_v w_v(10~\mathrm{mm}) / \sum_v A_v w_v(r)$, i.e., as many coding cells as a 10~mm patch with $p_E = 0.1$ (3.1 million); shown where $p_E \le 1$.
\end{itemize}

\subsection{\Cref{fig:noise} specifics}
\begin{itemize}
  \item Script: \texttt{papers/decbudget/figure5.py}; each panel group is cached separately (panels B--C and E took about 5~min and 9~h with 8 parallel jobs on a 6-core CPU shared with other runs; panel F about 1~min; the others take seconds).
  \item The patch pair and code of \cref{fig:example}. EEG: exact $\dsq$ for subsets of the GSN-256 electrodes, each with its own average reference (as \cref{fig:physics}G--I), with the instrument noise replaced by independent noise of the given density at every electrode.
  \item Panel A: the electrode with the largest code power; brain noise is the spiking (shot) and background noise, average reference.
  \item Panels B--C: evenly spread, farthest-point order of the GSN-256 electrodes; optimal, the greedy order of \cref{fig:physics}I (chosen with wet electrodes).
  \item Panel D: principal components of the data covariance (brain and wet instrument noise, summed over frequencies; the code's contribution is negligible) of each montage, in its reference-free coordinates. There, independent electrode noise is isotropic, so the components are the same for wet, dry, and noise-free electrodes. $\dsq$ is computed exactly for the data projected onto the first $k$ components ($k$ = 5 to 63).
  \item Panel E: a bad electrode has 100 times the wet noise power. At the code: electrodes ranked by the magnitude of the code difference (\textit{A}$-$\textit{B}) at each electrode; random: median over 50 draws.
  \item Panel F: the width of the Gaussian rate change (FWHM 25 to 500~ms, 21 values; peak rate fixed) and the amplitude of the wet instrument noise (0.1 to 30~\textmu V RMS in 1--40~Hz, 25 values; spectral shape of the wet preset). The event window is 4~s instead of 1~s, so that the periodic copies of the longest codes do not overlap; with the finer frequency grid, the code of \cref{fig:example} gives $\dsq = 0.23$ instead of 0.24. The dry preset has a steeper spectrum than the scaled wet noise, but gives nearly the same information as wet noise of equal RMS (0.058 vs.\ 0.059 at 188~ms).
\end{itemize}

\subsection{\Cref{fig:unrelated} specifics}
\begin{itemize}
  \item Script: \texttt{papers/decbudget/figure6.py}; about 11~min with 8 parallel jobs (panel D about 3~min, panel E about 4~min), plus a one-time download of the resting EEG.
  \item Panels A--B: run 1 (eyes open, 1~min) of subjects 1--30 of the PhysioNet EEG Motor Movement/Imagery dataset (BCI2000, 64 channels, 160~Hz; \citealp{schalk2004,goldberger2000}), average reference. Spectra: Welch, 2~s segments, median over channels. RMS and correlations: 1--40~Hz (FIR band-pass). Simulation: the 64 GSN-256 electrodes nearest the 10-10 positions, brain and wet instrument noise (and the body noise of panel F), from the model's cross-spectra.
  \item Panel C: the background power is scaled so that the total brain noise on the 256-channel EEG (background plus whole-cortex shot noise, 2.8~\textmu V) has the given RMS; the same scale applies at the intracranial contacts. The recorded-spike model (Poisson multi-unit activity at baseline plus the code) has no background modulation, so spikes are not shown in panels C--D.
  \item Panel D: a new background model for each cell, recalibrated to 15~\textmu V.
  \item Panel E: on each event the population response is $b\,a\,s_{\mathrm{pop}}(t - \tau)$, with $a \sim N(1, (0.5\kappa)^2)$, $\tau \sim N(0, (50\kappa~\mathrm{ms})^2)$, and $b = 0$ with probability $0.25\kappa$ (else 1); noise as in the noise stage. The projections of the whitened data onto the whitened templates of the two states at each frequency are sufficient statistics. The ideal observer's likelihood is marginalized over $a$ (analytically), $\tau$ (on a grid), and $b$; accuracy is estimated from $10^6$ simulated events (EEG) or $2 \times 10^5$ (others), with the same random numbers at every $\kappa$, and lapses enter exactly (error 1/2 on a lapse). The linear decoder uses the LDA direction of the exact means and pooled covariance of the same statistics, with the threshold midway between the class means. Both are reported as accuracy-equivalent $\dsq = (2\Phi^{-1}(\mathrm{accuracy}))^2$; at $\kappa = 0$ the exact $\dsq$ (\texttt{decode/cognitive.py}).
  \item Panel F: imperfect cleaning projects out the span of the six topographies $t_i + e_i$, with $e_i$ random and orthogonal to $t_i$ and $|e_i|^2 = 0.01/0.99\,|t_i|^2$, which leaves about 1\% of each component's power. Code-related eye signal: blinks and horizontal eye movements, 0 in state \textit{A} and 3~\textmu V (at the electrode where each is largest) in state \textit{B}, with the code's population time course. The brain's share is $\dsq$ with the eye signal removed (code-unrelated body signals kept) divided by $\dsq$ with it.
\end{itemize}

\subsection{\Cref{fig:decoders} specifics}
\begin{itemize}
  \item Script: \texttt{papers/decbudget/figure7.py}; about 25~min (most of it for the 64-channel learning curves).
  \item The patch pair and code of \cref{fig:example}, with \textit{A} and \textit{B} each against no code (as \cref{fig:unrelated}E), so that cognitive noise applies to each. Optimal 8: the first 8 electrodes of the greedy order of \cref{fig:physics}I (chosen with wet electrodes and without body signals). Common 8: the OpenBCI default montage, mapped onto GSN-256 (as \cref{fig:unrelated}F).
  \item Features: window means of each channel in ten 100~ms windows of the 1~s event (630 features for 64 channels, 70 for 8, in reference-free coordinates), drawn and scored as described in Methods (Decoder efficiency). Training sets of 10 to $10^5$ events per class; 100 independent training sets per size up to 1000 events, 20 up to 5000, 10 up to 20,000, and 4 above; the curves are means of the signed accuracy-equivalent $\dsq$ (negative below chance).
  \item Blinks: Poisson in time (0.3 per second, onsets uniform within the periodic event window), Gaussian waveform (FWHM 200~ms, band-passed like the data), peak amplitude log-normal (median 100~\textmu V at the electrode where the blink topography is largest, SD 0.3 in log units), with the blink topography of \cref{fig:unrelated}F. This gives about the same power as the Gaussian blink noise (20~\textmu V RMS), which it replaces; the other body noise stays Gaussian.
  \item Cognitive noise: as \cref{fig:unrelated}E, $\kappa = 0.5$. Ideal observers: exact $\dsq$ without cognitive noise; accuracy-equivalent $\dsq$ of \cref{fig:unrelated}E with it ($10^6$ simulated events for 64 channels, $4 \times 10^6$ for 8); with body signals, the blinks treated as Gaussian noise of the same power (a blink-aware observer could do better).
\end{itemize}

\subsection{\Cref{fig:generalization} specifics}
\begin{itemize}
  \item Script: \texttt{papers/decbudget/figure8.py}; about 12~min.
  \item Moving the code: both patch centres move by the same 3D displacement (nominal 1 to 40~mm), in eight directions spread evenly in the plane tangent to the cortical envelope at the midpoint of the pair; each centre goes to the source vertex nearest its displaced position within a geodesic distance of 1.5 times the displacement (plus one vertex spacing), so that it does not jump across a sulcus (\texttt{Code.relocated}). The actual distance moved is smaller than the nominal one on folded cortex (median 8~mm for 10~mm, 16~mm for 20~mm) and is used on the horizontal axis; nominal shifts of 1 and 3~mm moved the centres no further than 0 and 2~mm and are not shown.
  \item Exact calculation: with the original (\textit{A}, \textit{B}) and the moved code (\textit{A}$'$, \textit{B}$'$) as alternatives against no code, the per-frequency Gram matrices $\bm{\Gamma}_k$ of their templates give the transferred decoder's $\dprime = \mathbf{c}^\top \mathrm{Re}(\sum_k \bm{\Gamma}_k)\, \mathbf{c}' / \sqrt{\mathbf{c}^\top \mathrm{Re}(\sum_k \bm{\Gamma}_k)\, \mathbf{c}}$, with $\mathbf{c} = \mathbf{e}_A - \mathbf{e}_B$ and $\mathbf{c}' = \mathbf{e}_{A'} - \mathbf{e}_{B'}$, and the new person's own $\dsq = \mathbf{c}'^\top \mathrm{Re}(\sum_k \bm{\Gamma}_k)\, \mathbf{c}'$. $\agen = \dprime |\dprime| / \dsq_{\mathrm{own}}$ per direction (0 where the own information is zero); medians over directions.
  \item Spikes: the 1000 multi-unit sites of \cref{fig:example}, with the same neurons (each neuron's random draw decides whether it codes, for the original and the moved code alike). Noise: intracranial noise preset (LFP), wet or dry electrodes (EEG); the same for both people.
\end{itemize}

\subsection{\Cref{fig:pooled} specifics}
\begin{itemize}
  \item Script: \texttt{papers/decbudget/figure9.py}; about 1.7~h, mostly the forward models of the simulated people (about 25~s per person, 75~s with a new skull conductivity).
  \item Sets of 16 people (\cref{sec:m-gen}) with only cap placement, only skull conductivity, only the location of the code, or all three perturbed, and cap rotations with SD 1, 2, 3, 5, and $8^\circ$; the same random draws in every set. Electrodes: the same GSN-256 electrodes in every person (the 10-10, optimal, and common 8-electrode layouts of the template), moved with the cap. Electrode displacement: mean over the electrodes of a layout per person, median over people. Code displacement: mean over the two patch centres, median over people.
  \item Noise: wet or dry electrodes, the template's brain; $\agen$ as in \cref{eq:agen}, with signed $\dsq$ averaged over people (and over 20 random training sets for fewer than 15 people), computed exactly from the class means and noise covariances (\texttt{observers.alpha\_gen}).
\end{itemize}

\subsection{Software}
Python 3.12 with NumPy 2.5 and SciPy 1.18; MNE-Python 1.13 for the head model and montages \citep{gramfort2013}; LFPykernels 0.2 and NEURON 9.0 for the transfer kernels \citep{hagen2022}; scikit-learn 1.9 for the empirical decoders; Matplotlib 3.11 for the figures; PyTorch 2.15 and \texttt{zuna} 1.1.6 for the inferred channels of \cref{fig:physics}J--K. Each figure has its own script in \texttt{papers/decbudget/}, which caches its intermediate results. Our package is available at \href{https://github.com/mikexcohen/ephysbudget}{https://github.com/mikexcohen/ephysbudget}

% > ------ METHODS: SIMULATION AND OBSERVERS ------ < %

\section*{Acknowledgements}
Claude Opus 5.5 was used for coding and assistance with brainstorming, writing, and reviewing.

% \closecolumns
\section*{References}
\renewcommand{\bibsection}{}   % heading set above, full width
% \begin{multicols}{2}
\bibliographystyle{apalike}
\bibliography{references}
% \end{multicols}

\end{document}